\documentclass[journal=jctcce,manuscript=article,super=false,articletitle=true,maxauthors=0]{achemso}
\usepackage{graphicx}
\usepackage{dcolumn}
\usepackage{bm}
\usepackage{color}
\usepackage[table]{xcolor}
\usepackage{amsmath}
\usepackage{amssymb}

\usepackage[caption=false]{subfig}
\usepackage{float}
\usepackage{natmove}
\usepackage{multirow}
\usepackage{setspace}
\usepackage{array}
\usepackage{rotating}
\usepackage{comment}
\usepackage{booktabs}
\usepackage{siunitx}
\usepackage{threeparttable}
\usepackage{xr-hyper}
\makeatletter
\newcommand*{\addFileDependency}[1]{
  \typeout{(#1)}
  \@addtofilelist{#1}
  \IfFileExists{#1}{}{\typeout{No file #1.}}
}
\makeatother

\usepackage[colorlinks=true,linkcolor=blue,citecolor=blue,urlcolor=blue,filecolor=blue]{hyperref}
\usepackage{physics}
\usepackage{mathrsfs}
\usepackage{tabularx}
\usepackage{layouts}
\usepackage{ulem}
\setcitestyle{numbers,square}

\newcolumntype{C}{>{\centering\arraybackslash}X}

\def\QE{\textsc{Quantum ESPRESSO}\,}

\definecolor{tangerine}{rgb}{0.944,0.522,0}
\definecolor{brown}{rgb}{0.633,0.156,0.156}
\definecolor{lime}{rgb}{0.5,1.0,0.0313}
\definecolor{limedark}{rgb}{0.333, 0.666, 0.020}
\definecolor{applegreen}{rgb}{0.55, 0.71, 0.0}
\definecolor{green1}{rgb}{0.0, 0.5, 0.0}
\definecolor{green2}{rgb}{0.25, 0.5, 0.016}
\definecolor{BluBondi}{rgb}{0.00,0.58,0.71}
\definecolor{myred}{rgb}{0.784, 0.063, 0.180}  
\definecolor{mygreen}{rgb}{0.478,0.604,0.004}  
\definecolor{myblue}{rgb}{0.059,0.298,0.506}   

\newcommand{\editor}[2]{%
  \expandafter\newcommand\csname #1note\endcsname[1]{%
    \textcolor{#2}{(\textbf{#1:} {\it ##1})}}%
  \expandafter\newcommand\csname #1\endcsname[1]{%
    \textcolor{#2}{##1}}%
  \expandafter\newcommand\csname #1cancel\endcsname[1]{%
    \textcolor{#2}{\sout{##1}}}%
  \expandafter\newcommand\csname #1change\endcsname[2]{%
    \textcolor{#2}{\sout{##1} ##2}}%
  \newenvironment{#1text}{\color{#2}}{\color{black}}
}

\editor{LR}{limedark}
\editor{NM}{green}
\editor{TC}{purple}
\editor{note}{BluBondi}

\newcommand{\epfl}{Theory and Simulation of Materials (THEOS), and National Centre for Computational Design and Discovery of Novel Materials (MARVEL), \'Ecole Polytechnique F\'ed\'erale de Lausanne, CH-1015 Lausanne, Switzerland}

\newcommand{\cambridge}{Theory of Condensed Matter, Cavendish Laboratory, University of
Cambridge, Cambridge, CB3 0US, United Kingdom}

\newif\ifappmain \appmaintrue
\newif\ifappsi \appsitrue
\newcommand{\appsec}[1]{Appendix~\ref{#1}}
\newcommand{\theappendices}{the Appendices}

\newcommand\pos{\mathbf{r}}
\newcommand\q{\mathbf{q}}
\newcommand\G{\mathbf{G}}
\newcommand\kp{\mathbf{k}}

\hypersetup{hidelinks}
\SectionNumbersOn

\newcommand{\setxref}[2]{\expandafter\gdef\csname r@#1\endcsname{{#2}{}{}{}{}}}

\usepackage[section]{placeins}
\usepackage{etoolbox}

\AtBeginEnvironment{tabular*}{\small\setlength{\tabcolsep}{3pt}}

\newenvironment{acknowledgments}{\begin{acknowledgement}}{\end{acknowledgement}}

\appsifalse
\renewcommand{\appsec}[1]{Section~\ref{#1} of the Supporting Information}
\renewcommand{\theappendices}{the Appendices and in the Supporting Information}

\author{Luca Righetti}
\email{luca.righetti@epfl.ch}
\affiliation{\epfl}
\author{Nicola Marzari}
\affiliation{\epfl}
\alsoaffiliation{\cambridge}

\title{All-electron reconstruction for multireference calculations in plane-wave DFT}

\begin{document}
\setxref{eq:bare_coulomb_fourier}{S2}
\setxref{sec:conv_supercell}{S2}
\setxref{sec:pw_coulomb}{S1}

\begin{abstract}
Quantum embedding methods provide an effective framework for describing strongly correlated localized states, such as defects in solids. A key requirement of these approaches is the construction of an accurate local many-body Hamiltonian. In this work, we develop a general framework for constructing all-electron Hamiltonians in a localized Wannier-like basis directly from plane-wave density-functional theory calculations within the projector augmented-wave (PAW) formalism. We provide both the one-body and two-body matrix elements required for multireference calculations and demonstrate the importance of the all-electron reconstruction provided by PAW for obtaining quantitatively reliable local Coulomb interactions.  As a validation, we perform multireference calculations for the excitation energies of atoms and diatomic molecules, comparing the results with all-electron complete active space configuration interaction calculations in a Gaussian basis. The excitation energies obtained from the PAW Hamiltonian agree with the all-electron references to within a few tens of meV, an order of magnitude better than those obtained from norm conserving pseudopotentials. These results establish the present formalism as a robust foundation for constructing all-electron Hamiltonians for future quantum embedding calculations in extended systems.
\end{abstract}

\section{Introduction}

The accurate description of ground and excited states in correlated materials remains a central challenge in computational electronic-structure theory~\cite{Jones1989DFT,marzari2021electronic}. This problem is particularly demanding for systems in which localized correlated states are embedded within an extended crystalline environment, such as defects, impurities, and other localized electronic centers relevant for quantum information and communication technologies, light amplification, quantum computing and quantum sensing~\cite{dreyer2018first, wolfowicz2021quantum, weber2010quantum, koehl2011room, schirhagl2014nitrogen}. The electronic states of these systems frequently exhibit strong multireference character, requiring, e.g., high-level quantum chemistry methods for predictive accuracy~\cite{bockstedte2018abinitio, maze2011properties, ma2020firstprinciples, lischka2018multireference, thiering2019product}. 
In these cases, one requires a theoretical framework that is sufficiently accurate to describe strong local correlations while remaining computationally feasible for realistic extended systems. 
Kohn-Sham density-functional theory (KS-DFT) provides an efficient first-principles description of the full solid-state environment~\cite{marzari2021electronic}, but it is often insufficient to capture the multireference character of localized excited states. Conversely, many-body methods, such as dynamical mean-field theory (DMFT)~\cite{kotliar2006electronic} and quantum chemistry approaches~\cite{lischka2018multireference}, offer an accurate treatment of local electronic correlations but remain computationally expensive for large or extended systems.
This challenge has led to the development of several quantum embedding frameworks that treat the extended system at a lower level of theory, usually mean-field, while describing a selected correlated subspace using an accurate many-body solver. Such approaches can achieve a favorable balance between accuracy and computational cost. Representative examples include density matrix embedding theory (DMET)~\cite{knizia2012density, sun2016quantum}, quantum defect embedding theory (QDET)~\cite{ma2021quantum, vorwerk2022quantum, Chen_2025}, and self-energy embedding theory (SEET)~\cite{seeLaa_2015, nguyenlan2016rigorous}.

In a recently developed Green's-function-based embedding framework~\cite{ale2026}, it has been shown how a quantum embedding scheme can be formulated within a sum-over-poles (SOP) representation~\cite{chiarotti2022}. This approach  provides a promising route for the study of defects and other correlated local systems, in which the correlated region is described by a local Green's function, $G_{\mathrm{loc}}$. The evaluation of $G_{\mathrm{loc}}$ requires solving an effective many-body Hamiltonian defined within a chosen active space, and this Hamiltonian must contain accurate local one-body terms and two-body Coulomb interactions. In this work, we develop the methodology required to reconstruct a local many-body Hamiltonian from plane-wave DFT calculations and validate the approach through benchmark multireference calculations.

A key element in constructing this Hamiltonian from plane-wave pseudopotential calculations is the accurate evaluation of the local Coulomb matrix elements. Since these interactions are sensitive to the representation of the wavefunctions, a smooth norm conserving (NC) pseudopotential~\cite{hamann1979norm} description may not be sufficient, especially for localized states. Many DFT calculations rely on NC pseudopotentials because of their conceptual simplicity and straightforward implementation; however, they do not guarantee an accurate description of local Coulomb interactions due to the missing nodal structure and the modified radial shape inside the cutoff radius. To address this, we adopt the projector augmented-wave (PAW) formalism~\cite{Blochl, Kresse}, which allows the reconstruction of the all-electron character of the wavefunctions inside the augmentation regions. In particular, we evaluate the local Coulomb matrix elements within the PAW formalism using Wannier functions and \textsc{Quantum ESPRESSO} (QE)~\cite{giannozzi_quantum_2009} and derive the corresponding one-body matrix elements from the PAW total energy functional~\cite{Kresse}, including the explicit core-valence exchange. The resulting Hamiltonian can then be solved using standard multireference methods. In passing, we note that PAW Coulomb matrix elements are also available in \textsc{VASP}~\cite{kresse1996efficient} for constrained random-phase approximation calculations~\cite{aryasetiawan2004frequency,nomura2012effective}. To validate the approach, we benchmark excitation energies against all-electron quantum chemistry and explicit all-electron plane-wave calculations. The results demonstrate that the PAW all-electron reconstruction is essential for obtaining quantitatively reliable local Coulomb interactions, leading to a substantial improvement in accuracy. These benchmarks lay the groundwork for applying the present methodology to correlated defects in extended systems. 
The remainder of this paper is organized as follows. In Sec.~\ref{sec:method}, we introduce the theoretical framework, derive the one- and two-body matrix elements entering the effective many-body Hamiltonian, and describe the workflow for performing multireference calculations. In Sec.~\ref{sec:results}, we present benchmark results for Coulomb matrix elements, core-valence interaction, and excitation energies of atoms and diatomic molecules, demonstrating the importance of the PAW all-electron reconstruction through comparisons with NC pseudopotentials and all-electron quantum chemistry calculations. Additional derivations, convergence tests, results and implementation details are provided in \theappendices.

\section{Method}
\label{sec:method}
In this Section, we first provide a brief overview of the PAW formalism. We then derive the one-body and two-body matrix elements entering the many-body Hamiltonian within this framework. Finally, we describe how the Hamiltonian is constructed from the underlying KS-DFT calculation and diagonalized using a multireference approach.
For an active-space manifold of localized orbitals, the Hamiltonian is written as
\begin{equation}
\label{eq:H_many}
\hat{H} = \sum_{ij} h_{ij}\hat{a}^{\dagger}_i \hat{a}_j
    + \frac{1}{2}\sum_{ijab} V_{ij}^{ab}
    \hat{a}^{\dagger}_i \hat{a}^{\dagger}_j \hat{a}_b \hat{a}_a
\end{equation} 
where $h_{ij}$ and $V_{ij}^{ab}$ denote the one- and two-body matrix elements, respectively, and the indices label localized single-particle spin orbitals, such as Wannier or atomic orbitals.
In the calculations presented here, the localized active space is represented by (ortho-)atomic orbitals, which are well suited for isolated atoms. This choice is consistent with the formalism described below, since maximally localized Wannier functions (MLWFs)~\cite{prb1997} are constructed by first projecting atomic-like trial orbitals onto the Kohn–Sham subspace and orthonormalizing the resulting functions. The subsequent Wannier localization corresponds to an additional unitary rotation that minimizes the spread functional~\cite{MLWF}. For the atoms, this final localization step is omitted, so the active space is spanned directly by the projected (ortho-)atomic orbitals.

\subsection{Projector augmented-wave (PAW) formalism}
In this Section, we provide a concise overview of the PAW formalism, focusing on the charge density and total-energy functional, which constitute the key ingredients for the derivations presented below.
The all-electron (AE) wavefunction $\ket{\psi_n}$ is obtained from the pseudo (PS) wavefunction $\ket*{\tilde{\psi}_n}$ by means of a linear transformation~\cite{Kresse, Blochl}:
\begin{equation}
\label{eq:pawwfn}
    \ket{\psi_n} = \ket*{\tilde{\psi}_n} + \sum_{l}(\ket*{\phi_{l}}-\ket*{\tilde{\phi}_{l}}) \bra*{\beta_{l} }\ket*{\tilde{\psi}_n}.
\end{equation}
The atom-centered AE partial-wave corrections, $\ket{\phi_{l}}-\ket*{\tilde{\phi}_{l}}$, restore the correct nodal structure and radial shape of the wavefunction inside the PAW augmentation spheres. Outside the augmentation radius, the AE and PS partial waves coincide, so that the wavefunction is described solely by the smooth pseudo wavefunction $\ket*{\tilde{\psi}_n}$. The indices $l$, $m$, $f$, and $g$ label partial waves and projectors. Starting from the PAW transformation of the wavefunction, the corresponding charge density can be written as proposed by Blöchl~\cite{Blochl}:
\begin{equation}
    n(\pos)= \tilde{n}(\pos) + n^1(\pos) - \tilde{n}^1(\pos) .
\end{equation}
This expression separates the smooth pseudo charge density, $\tilde{n}(\pos)$, from the on-site all-electron correction, $n^1(\pos)-\tilde{n}^1(\pos)$. In the following, we employ an equivalent formulation in which the charge density includes a compensation charge, $\hat{n}(\pos)$~\cite{Kresse}:
\begin{equation}
\label{eq:charge_den}
    n(\pos)= (\tilde{n}(\pos) + \hat{n}(\pos)) + n^1(\pos) - (\tilde{n}^1(\pos) + \hat{n}(\pos)).
\end{equation}
The introduction of a compensation charge cancels the multipole moments outside the augmentation region, making it possible to separate the electrostatic interaction into a smooth contribution and a localized on-site contribution. 
Starting from the decomposition of the total charge density in Eq.~\eqref{eq:charge_den}, the PAW total-energy functional is derived following Ref.~\cite{Kresse}. Analogously to the charge density, the total energy naturally decomposes into three contributions:
\begin{equation}
    E = \tilde{E} + E^1 - \tilde{E}^1
    \label{eq:total_en}
\end{equation}
which are given by 
\begin{align}
\tilde{E} = &
\sum_n f_n \langle \tilde{\psi}_n | -\frac{1}{2}\Delta | \tilde{\psi}_n \rangle +
E_{\mathrm{xc}}
\!\left[ \tilde{n}+\hat{n}+\tilde{n}_c
\right] +
E_{\mathrm{H}} \!\left[\tilde{n}+\hat{n}\right] \nonumber\\
&\quad
+ \int
v_{\mathrm{ext}}
\!\left[
\tilde{n}_{Zc}
\right] \left[ \tilde{n}(\mathbf r)+\hat{n}(\mathbf r)
\right]
\,d\mathbf r, 
\label{eq:Etilde}
\end{align}

\begin{align}
E^{1} =&
\sum_{(l,m)}
\rho_{lm}
\langle
{\phi}_{l}
|
-\frac{1}{2}\Delta
|
{\phi}_{m}
\rangle
+
E_{\mathrm{xc}}
\!\left[
{n}^{1}+{n}_c
\right]
+
E_{\mathrm{H}}
\!\left[
{n}^{1}
\right]
\nonumber\\
&\quad
+
\int
v_{\mathrm{ext}}
\!\left[{n}_{Zc}
\right]
\left[
{n}^{1}(\mathbf r)
\right]
\,d\mathbf r,
\label{eq:E1}
\end{align}

\begin{align}
\tilde{E}^{1} =&
\sum_{(l,m)}
\rho_{lm}
\langle
\tilde{\phi}_{l}
|
-\frac{1}{2}\Delta
|
\tilde{\phi}_{m}
\rangle
+
E_{\mathrm{xc}}
\!\left[
\tilde{n}^{1}+\hat{n}+\tilde{n}_c
\right]\nonumber\\
&\quad
+
E_{\mathrm{H}}
\!\left[
\tilde{n}^{1}+\hat{n}
\right]
+
\int
v_{\mathrm{ext}}
\!\left[
\tilde{n}_{Zc}
\right]
\left[
\tilde{n}^{1}(\mathbf r)+\hat{n}(\mathbf r)
\right]
\,d\mathbf r.
\label{eq:tildeE1}
\end{align}
In the equations, we defined $\rho_{lm}=\sum_n f_n \braket*{\tilde{\psi}_n}{\beta_{l}}\braket*{\beta_{m}}{\tilde{\psi}_n}$, where $f_n$ are the orbital occupations. For a complete definition of all quantities, see Sec.~IIA of Ref.~\cite{Kresse}.

\subsection{Two-body term in Wannier basis}

Within the PAW formalism, the two-body term of Eq.~\eqref{eq:H_many} is decomposed into three main contributions~\cite{exc_corr_2005}:
\begin{equation}
\label{eq:integrals}
   V^{ab}_{ij} = \tilde{V}^{ab}_{ij} + V^{ab,1}_{ij} - \tilde{V}^{ab, 1}_{ij} .
\end{equation}
Here, the first term $\tilde{V}^{ab}_{ij}$ denotes the smooth pseudo contribution, which is evaluated in the plane-wave basis. The terms $V^{ab,1}_{ij}$ and $\tilde{V}^{ab,1}_{ij}$ are instead on-site terms, computed inside the PAW augmentation spheres using AE and PS partial waves, respectively. This decomposition is exact for a complete partial-wave expansion and non-overlapping augmentation spheres~\cite{Blochl}.
In our implementation, the two-electron integrals are formulated in terms of Wannier functions (WFs)~\cite{MLWF}. This choice provides a flexible framework that can be applied beyond the atomic benchmark systems considered here. Using WFs allows us to describe the localized subspace in more general extended systems, such as defects or impurities~\cite{Dreyer22}. Additionally, the resulting integral expression is not restricted to WFs and can also be used for other localized basis sets, such as (ortho-) atomic orbitals, and for delocalized ones, such as KS states. 
Recalling the general definition of a Wannier function,
\begin{equation}
\label{eq:wannier}
    \ket{\mathbf{R}\alpha} = \frac{1}{\sqrt{\Omega} N_k} \sum_\kp e^{-i\kp\cdot\mathbf{R}} \sum_{n} U^{\kp}_{n \alpha}\ket{\psi_{n \kp}},
\end{equation}
we will always refer from now on to the normalized PAW wavefunction rotated in the Wannier gauge
$\frac{1}{\sqrt{\Omega}}\sum_{n} U^{\kp}_{n \alpha} \ket{\psi_{n \kp}} \equiv \ket{\psi_{\alpha \kp}}$, with $\int_{\Omega} |\psi_{n\kp}(\pos)|^2 d\pos = \Omega$ over the unit cell of volume $\Omega$, so that $\psi_{\alpha\kp}$ is normalized to one. Greek indices $\alpha$, $\beta$, $\gamma$, and $\delta$ label Wannier orbitals, $\mathbf{R}$ is a lattice vector, and $\mathbf{T}$ is the position of an atom in the unit cell.
The two-body interaction that we want to evaluate is written in Wannier basis as
\begin{equation}
\label{eq:int}
    V^{\alpha\beta}_{\gamma\delta}= \int \braket*{\mathbf{0}\gamma}{\pos}\braket*{\mathbf{0}\delta}{\pos'}\frac{1}{|\pos - \pos'|}\braket*{\pos}{\mathbf{0}\alpha}\braket*{\pos'}{\mathbf{0}\beta}\,d\pos \,d\pos'.
\end{equation}
We restrict the Wannier functions to the site at $\mathbf{R}=\mathbf{R'}=\mathbf{R''}=\mathbf{R'''}= \mathbf{0}$, since our goal is to describe a localized, non-periodic active subspace.
Starting from Eq.~\eqref{eq:integrals}, we decompose the two-electron Coulomb integral into its PAW contributions. In the Wannier basis, the smooth pseudo contribution is given by
\begin{equation}
     \tilde{V}^{\alpha\beta}_{\gamma\delta}
     =
     \frac{1}{N_k^2}
     \sum_{\mathbf q}
     \sum_{\mathbf G}
     n^{\mathbf q}_{\gamma\alpha}(\mathbf G)
     n^{\mathbf q\,*}_{\beta\delta}(\mathbf G)
     V(\mathbf q+\mathbf G).
\end{equation}
Here, the momentum transfer is defined as $\mathbf q=\mathbf k'-\mathbf k$, and $\mathbf G$ denotes a reciprocal-lattice vector. The quantity $V(\q+\G)$ is the bare Coulomb kernel in reciprocal space, as defined in Eq.~\eqref{eq:bare_coulomb_fourier}. The complete derivation of the smooth pseudo contribution is presented in \appsec{sec:pw_coulomb}. The pair density is expressed by including the PAW compensation charge~\cite{Kresse}
\begin{equation}
    n_{\gamma\alpha}^{\q}(\pos)
    =
    \tilde{n}^{\q}_{\gamma\alpha}(\pos)
    +
    \hat{n}^{\q}_{\gamma\alpha}(\pos).
\end{equation}
The compensation charge is defined using PAW projectors $\beta_l$:
\begin{equation}
\label{eq:comp_charge}
    \begin{aligned}
        \hat{n}_{\gamma\alpha}^{\q}(\pos)
    = \sum_{\kp}\sum_{\mathbf{R}}\sum_{\mathbf{T}}
    \sum_{lm\in\mathbf{T},L} e^{-i\q\cdot(\pos -\mathbf{R})}
    \hat{Q}^L_{lm}(\pos - \mathbf{R}-\mathbf{T}) \\
    \braket*{\tilde{\psi}_{\gamma\kp}}{\beta_l}
    \braket*{\beta_m}{\tilde{\psi}_{\alpha,\kp+\q}},
\end{aligned}
\end{equation}
where $\mathbf{R}$ runs over the lattice vectors, $\mathbf{T}$ over the atoms in the unit cell, and the overlap $\braket*{\tilde{\psi}_{\gamma\kp}}{\beta_l}$ has to be evaluated at $\kp$ and $\kp+\q$. The quantity $\hat{Q}^L_{lm}(\pos)$ is defined in Eq.~(27) of Ref.~\cite{Kresse}.
The AE on-site contribution to the two-electron integral is obtained by expanding the PAW all-electron pair densities inside the augmentation spheres. In this region, the product of two all-electron wavefunctions can be expressed in terms of atom-centered partial waves, with coefficients determined by the projection of the pseudo wavefunctions onto the PAW projectors. For a given pair of states, the on-site density in the augmentation sphere of the atom at $\mathbf{T}$ is
\begin{equation}
    n^{1,\q}_{\gamma\alpha}(\pos)
    =
    \sum_{lm\in\mathbf{T}}
    \rho^{\gamma\alpha,\q}_{lm}
    \braket{\phi_l}{\pos}
    \braket{\pos}{\phi_m},
\end{equation}
where
\begin{equation}
    \rho^{\gamma\alpha,\q}_{lm}
    = \sum_{\kp}
    \braket*{\tilde{\psi}_{\gamma\kp}}{\beta_l}
    \braket*{\beta_m}{\tilde{\psi}_{\alpha,\kp+\q}} .
\end{equation}
The coefficients $\rho^{\gamma\alpha,\q}_{lm}$ therefore contain the dependence on the extended pseudo wavefunctions, while the products of partial waves describe the local all-electron character inside the augmentation region.
The corresponding AE integral contribution can then be written as
\begin{equation}
    V^{\alpha\beta,1}_{\gamma\delta}
    = \frac{1}{N_k^3}
    \sum_{\q}\sum_{\mathbf{T}}
    \int
    \frac{
    n^{1,\q}_{\gamma\alpha}(\pos)
    n^{1,\q*}_{\beta\delta}(\pos')
    }{
    |\pos-\pos'|
    }
    \,d\pos\,d\pos' .
\end{equation}
Substituting the partial-wave expansion of the pair densities into this expression leads to
\begin{equation}
\begin{aligned}
V^{\alpha\beta,1}_{\gamma\delta}
= \frac{1}{ N_k^3}
\sum_{\q}\sum_{\mathbf{T}}
\sum_{lmfg\in\mathbf{T}}
K_{lmfg}\,
\rho^{\gamma\alpha,\q}_{lm}
\rho^{\beta\delta,\q *}_{gf},
\end{aligned}
\end{equation}
where the atomic four-index Coulomb integral is
\begin{equation}
\begin{aligned}
\label{eq:K_ijkl}
K_{lmfg} = \int \frac{ \braket{\phi_l}{\pos} \braket{\pos}{\phi_m} \braket{\phi_{f}}{\pos'} \braket{\pos'}{\phi_{g}}}{|\pos-\pos'|}
\,d\pos\,d\pos' .
\end{aligned}
\end{equation}
Further details on the evaluation of this integral can be found in the work of Paier \textit{et al.}~\cite{exc_corr_2005}.
Thus, the all-electron contribution separates naturally into two parts: the local Coulomb integrals $K_{lmfg}$, which depend only on the AE PAW partial waves, and the projector coefficients $\rho^{\gamma\alpha,\q}_{lm}$ and $\rho^{\beta\delta,\q*}_{gf}$, which connect these local atomic quantities to the pseudo plane waves. 
The third term in Eq.~\eqref{eq:integrals} is very similar to the all-electron on-site integral $V^{ab,1}_{ij}$. The PS partial waves replace the AE ones, and the added compensation charge modifies the atomic Coulomb integral of Eq.~\eqref{eq:K_ijkl}.
The compensation charge can be incorporated by introducing the term
\begin{equation}
\tilde{P}_{lm}(\pos)
= \braket*{\tilde{\phi}_l}{\pos} \braket*{\pos}{\tilde{\phi}_m} + \sum_L \hat{Q}^{L}_{lm}(\pos),
\end{equation}
which allows us to rewrite the one-center Coulomb integral of the PS partial waves
\begin{equation}
\tilde{K}_{lmfg}
= \int \frac{ \tilde{P}_{lm}(\pos) 
\tilde{P}_{fg}(\pos')}{|\pos-\pos'|} \,d\pos\,d\pos',
\end{equation}
so that
\begin{equation}
\tilde{V}^{\alpha\beta,1}_{\gamma\delta}
= \frac{1}{N_k^3}
\sum_{\q}\sum_{\mathbf{T}}
\sum_{lmfg\in\mathbf{T}}
\tilde{K}_{lmfg}\,
\rho^{\gamma\alpha,\q}_{lm}
\rho^{\beta\delta,\q *}_{gf}.
\end{equation}

\subsection{One-body term in Wannier basis}
\label{sec:one_body}
The one-body term of the Hamiltonian in Eq.~\eqref{eq:H_many} accounts for the kinetic energy and external potential contributions. In addition, within the frozen-core approximation, it must also account for the Hartree and exchange interaction between the core and valence electrons. Although these terms are already contained in the KS Hamiltonian, within the PAW formalism, the corresponding operator includes additional augmentation contributions arising from the all-electron reconstruction. To derive the correct one-body operator, we therefore start from the PAW total energy functional (see Ref.~\cite{Kresse}). We first isolate the kinetic energy and external potential contributions from the total energy functional:
\begin{equation}
\begin{aligned}
E_{\mathrm{kin}} + E_{\mathrm{ext}}
=&
\sum_n f_n
\langle \tilde{\psi}_n | -\tfrac{1}{2}\Delta
| \tilde{\psi}_n \rangle \\
& +\int v_{\mathrm{ext}}[\tilde{n}_{Zc}](\pos) [\tilde{n}(\pos)+\hat{n}(\pos)]\,d\pos \\
& + \sum_{lm}\rho_{lm} [ \langle \phi_{l} |
-\tfrac{1}{2}\Delta | \phi_{m} \rangle - \langle \tilde{\phi}_{l} |
-\tfrac{1}{2}\Delta
| \tilde{\phi}_{m} \rangle
]
\\
&+
\int v_{\mathrm{ext}}[n_{Zc}](\pos)\,n^1(\pos)\,d\pos
\\
&-
\int v_{\mathrm{ext}}[\tilde{n}_{Zc}](\pos)
\left[\tilde{n}^1(\pos)+\hat{n}(\pos)\right]\,d\pos.
\end{aligned}
\end{equation}
Here, $v_{\mathrm{ext}}(\pos)$ has the form of a Hartree potential 
\begin{equation}
    v_{\mathrm{ext}}[n_{Zc}](\pos)= \int \frac{n_{Zc}(\pos')}{|\pos-\pos'|}\,d\pos'.
\end{equation}
The quantity $n_{Zc}$ represents the ionic core, i.e. the nuclear plus frozen core charge, while $\tilde{n}_{Zc}$ is the pseudized counterpart. 
We then take the derivative of the energy
with respect to the pseudo density matrix
\begin{equation}
\tilde{\rho}
=
\sum_n f_n
\ket*{\tilde{\psi}_n}
\bra*{\tilde{\psi}_n},
\end{equation}
which yields
\begin{equation}
T+V_{\mathrm{ext}}
=
\frac{d(E_{\mathrm{kin}}+E_{\mathrm{ext}})}
{d \tilde{\rho}}
\end{equation}
and we obtain the expression for the PAW one-body operator
\begin{equation}
\begin{aligned}
T+V_{\rm ext}
 = -\tfrac12\Delta + v_{\rm ext}[\tilde n_{Zc}] + \sum_{lm}|\beta_{l}\rangle\,D_{lm}\,\langle\beta_{m}| 
\end{aligned}
\label{eq:one_body}
\end{equation}
with 
\begin{equation}
\label{eq:one_body2}
\begin{aligned}
D_{lm}
 =& \langle\phi_{l}|-\tfrac12\Delta+v_{\rm ext}[n_{Zc}^{\mathbf{T}}]|\phi_{m}\rangle \\
  &-\langle\tilde\phi_{l}|-\tfrac12\Delta+v_{\rm ext}[\tilde n_{Zc}^{\mathbf{T}}]|\tilde\phi_{m}\rangle \\
  & +\sum_{L}\int \hat{Q}^{L}_{lm}(\pos-\mathbf{T})
  \big(v_{\rm ext}[\tilde n_{Zc}](\pos) \\
  &\qquad\qquad -v_{\rm ext}[\tilde n_{Zc}^{\mathbf{T}}](\pos)\big)\,d\pos.
\end{aligned}
\end{equation}
Here, $\tilde n_{Zc}$ is the pseudized charge of all atoms, and $n_{Zc}^{\mathbf{T}}$ and $\tilde n_{Zc}^{\mathbf{T}}$ are the charges of the atom at $\mathbf{T}$.
The exchange interaction between core and valence electrons is missing in this final expression [Eq.~\eqref{eq:one_body}]. Within DFT, this interaction is approximated through the exchange-correlation potential, which is a nonlinear functional of the total charge density. As a consequence, separating the core and valence charge densities introduces an error in the evaluation of the potential. To account for this effect, nonlinear core corrections (NLCC)~\cite{Louie1982NLCC} are commonly employed in DFT calculations. 
In this work, we employ two different approaches to evaluate the exchange contribution to the one-body term, depending on the choice of pseudopotential. For NC pseudopotentials, the core orbitals are not explicitly available. Therefore, the core-valence exchange interaction is approximated through the exchange-correlation potential by taking the difference between $v_{\mathrm{xc}}$ computed with and without the pseudized core charge
\begin{equation}
\label{eq:v_xc_nc}
\Delta v_{\mathrm{xc}}^{cv}(\mathbf r)
= v_{\mathrm{xc}}
 [n_v^0 +\tilde{n}_c](\pos) - v_{\mathrm{xc}}[n_v^0](\pos).
\end{equation}
Here, $n_v^0$ is the self-consistent reference valence density, and $\tilde n_c$ is the pseudized core density.
A detailed discussion of this approximation is provided in Appendix~\ref{sec:core_valence_xc}.
In contrast, the PAW dataset provides access to the core orbitals inside the augmentation spheres, making it possible to evaluate the explicit core-valence exchange integral~\cite{xu2010paw}
\begin{equation}
\label{eq:exch_int}
   K^c_{lm} = \int \frac{ \braket{\phi_{l}}{\pos} \braket{\pos}{\phi_c} \braket{\phi_c}{\pos'} \braket{\pos'}{\phi_{m}}}{|\pos-\pos'|}
\,d\pos\,d\pos'.
\end{equation}
Here, the index $c$ denotes the AE spatial core orbitals and $l$, $m$ the AE partial waves of the valence PAW orbitals. Because the frozen-core orbitals are strongly localized, we approximate the core exchange matrix element by its one-center contribution inside the augmentation sphere. We verify that, for all core orbitals considered, the charge outside the augmentation radius is smaller than $3\times10^{-6}$ (below $10^{-9}$ for Fe-Cu). We reiterate that, for NC pseudopotentials, an exact evaluation of the core–valence exchange contribution is not possible because the frozen-core orbitals are not explicitly available.
The final expression for the one-body operator is evaluated in the Wannier basis by applying the same transformation used for the two-body term
\begin{equation}
\label{eq:one_body_final}
\begin{aligned}
& h^{\mathrm{FC, NC}}_{\gamma \delta} = \bra{\gamma} T + V_{\rm ext} \ket{\delta} + \bra{\gamma}\Delta v_{\mathrm{xc}}^{cv} \ket{\delta} \\
& h^{\mathrm{FC, PAW}}_{\gamma \delta} = \bra{\gamma} T + V_{\rm ext} \ket{\delta} - \sum_c^{\mathrm{core}} K_{\gamma\delta}^c .
\end{aligned}
\end{equation}
Here, $\ket{\gamma}$ and $\ket{\delta}$ refer to the pseudo part of the orbitals. For NC pseudopotentials, $D_{lm}$ in Eq.~\eqref{eq:one_body} reduces to the fixed Kleinman-Bylander coefficients~\cite{kleinman1982efficacious} of the pseudopotential.
The exchange interaction in the Wannier basis is 
\begin{equation}
K_{\gamma\delta}^{c}
= \frac{1}{N_k}
\sum_{\mathbf{k}}\sum_{\mathbf{T}}\sum_{lm\in\mathbf{T}}
\braket*{\tilde{\psi}_{\gamma\mathbf{k}}}{\beta_{l}}
K_{lm}^{c}
\braket*{\beta_{m}}{\tilde{\psi}_{\delta\mathbf{k}}}.
\end{equation}
In summary, the Hamiltonian of Eq.~\eqref{eq:H_many} is defined by the two-body matrix elements of Eq.~\eqref{eq:integrals}, which include the all-electron reconstruction inside the augmentation spheres, and by the frozen-core one-body term of Eq.~\eqref{eq:one_body_final}, both expressed in the Wannier basis.

\subsection{Multireference calculation from KS-DFT}
\label{sec:method_ham}
\begin{figure*}
    \centering
    \includegraphics[width=0.8\textwidth]{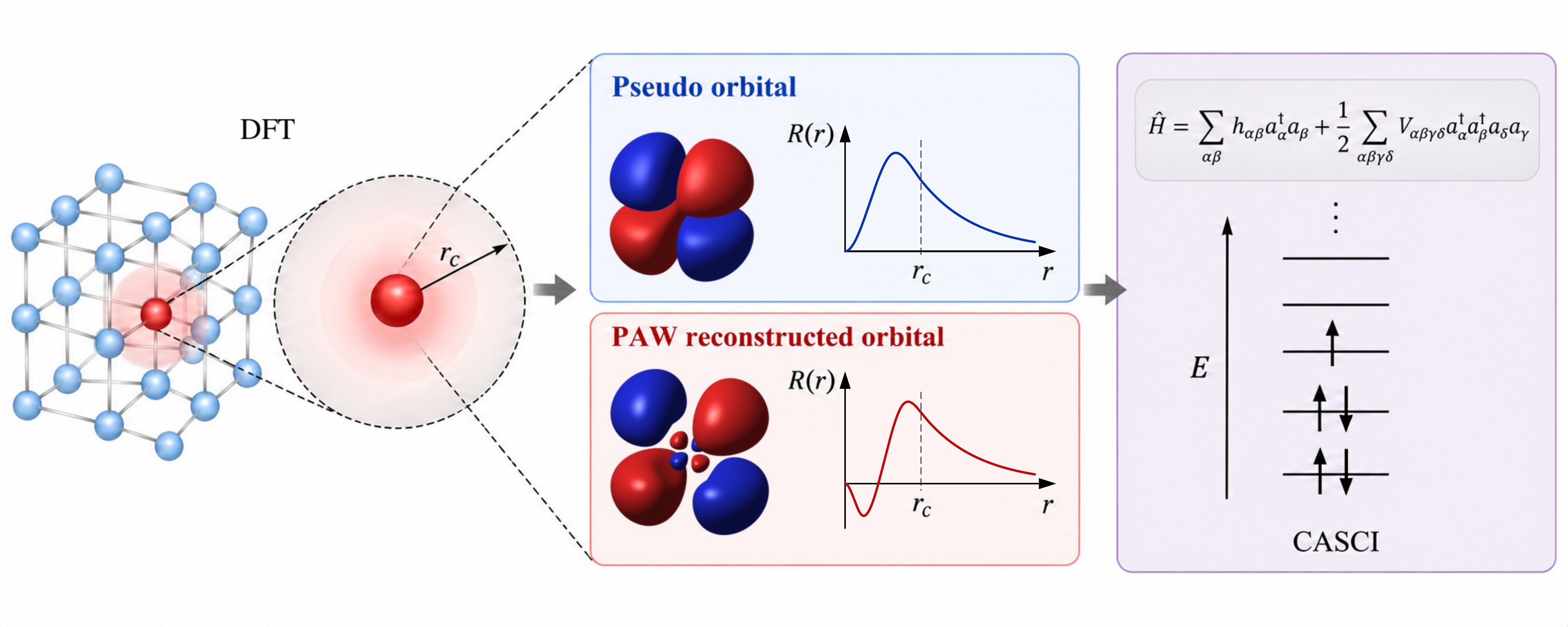}
    \caption{Schematic of the workflow. A plane-wave KS-DFT calculation provides the wavefunctions of the localized system. The PAW transformation reconstructs
    the all-electron orbital inside the augmentation sphere. The localized orbitals are used to build the one- and two-body matrix elements of the local many-body Hamiltonian, which is then diagonalized within the active space using CASCI.}
    \label{fig:schematic}
\end{figure*}
In this Section, we describe the workflow adopted to perform multireference calculations starting from a plane-wave KS-DFT calculation, summarized in Fig.~\ref{fig:schematic}. First, a self-consistent KS-DFT calculation is performed to obtain the single-particle electronic structure. A localized active space is then constructed by projecting a set of atomic orbitals onto the KS subspace and orthonormalizing the resulting functions. For the atomic benchmark systems considered in this work, the resulting (ortho-)atomic orbitals provide a natural localized basis for representing the correlated subspace. For molecules and extended systems, the active space is spanned by WFs; the projected (ortho-)atomic orbitals used here are WFs without the localization step, so the same workflow applies.
The one-body and two-body matrix elements derived in the previous sections are evaluated over the full set of orbitals treated explicitly in the KS calculation, yielding the effective many-body Hamiltonian of Eq.~\eqref{eq:H_many}. Pseudopotential core states are not explicitly included in the KS calculation and their contribution enters only through the ionic potential and the core-valence exchange term discussed in Sec.~\ref{sec:one_body}. Explicit KS orbitals outside the active space, such as the $3s$ and $3p$ semicore shells of the transition metals, are treated as doubly occupied inactive orbitals; their Hartree and exchange interactions with the active electrons are incorporated into an effective one-body operator by the CASCI solver. The resulting calculation is therefore formally equivalent to a frozen-core CASCI calculation~\cite{levine2021cas}. At this stage, the distinction between the NC and PAW Hamiltonians arises from the different treatment of core-valence exchange in Eq.~\eqref{eq:one_body_final} and from the all-electron reconstruction of the wavefunctions inside the core. The orbital partitioning used for each atom and the construction of the effective one-body operator are detailed in Appendix~\ref{app:active_space}.
Finally, the Hamiltonian is diagonalized within the chosen active space to obtain the correlated many-body eigenstates and the corresponding excitation energies.

\section{Results}
\label{sec:results}
\subsection{PAW reconstruction of Coulomb interaction}

\begin{table}[t]
    \centering
    \caption{Comparison of bare Coulomb matrix elements computed using NC pseudopotentials and PAW datasets with explicit AE calculations. For N the AE values are computed using the bare Coulomb potential ($-Z/r$) in \textsc{Quantum ESPRESSO}. For Fe the AE values are extracted from \textsc{PySCF}~\cite{sun2020pyscf} with converged cc-pVQZ-DK basis set~\cite{balabanov2005systematically}. Values are reported for the $2p$ valence orbitals of N and the $3d$ valence orbitals of Fe. All values are in eV.}
    \label{tab:ae_coulomb_matrix_elements}

    \renewcommand{\arraystretch}{1.2}
    \setlength{\tabcolsep}{7.2pt}

    \begin{tabular*}{\columnwidth}{@{\extracolsep{\fill}} llccc}
        \hline\hline
        Atom & Orbitals & QE NC & QE PAW & QE AE  \\
        \hline
        N   & $(2p2p \mid 2p2p)$  & 18.97 & 18.99 &  19.00 \\       
        \hline\hline
        Atom & Orbitals & QE NC & QE PAW & \textsc{PySCF}  \\
        Fe  & $(3d3d \mid 3d3d)$ & 21.30 & 22.30 &  22.30 \\
        \hline\hline
    \end{tabular*}
\end{table}

\begin{table*}[t]
    \centering
    \caption{Comparison of bare Coulomb matrix elements computed using NC pseudopotentials and PAW datasets. The table reports on-site Coulomb matrix elements for $3s$ and $3d$ orbital channels in selected transition-metal atoms. The difference is defined as $\Delta = V_{\mathrm{PAW}} - V_{\mathrm{NC}}$. The mean absolute difference between PAW and NC Coulomb matrix elements is computed for $3s$ and $3d$ together. All values are given in eV.}
    \label{tab:coulomb_matrix_elements}

    \renewcommand{\arraystretch}{1.2}
    \setlength{\tabcolsep}{8pt}

    \begin{tabular*}{\textwidth}{@{\extracolsep{\fill}} llccc}
        \hline\hline
        Atom & Orbitals & QE NC & QE PAW & $\Delta$  \\
        \hline
    V   & $(3s3s \mid 3s3s)$  & 25.65 & 25.83 &  0.18 \\ 
    & $(3d3d \mid 3d3d)$  & 17.87 & 18.23 &  0.36 \\[0.3em]
    Fe  & $(3s3s \mid 3s3s)$  & 30.64 & 30.18 & -0.46 \\
    & $(3d3d \mid 3d3d)$  & 21.30 & 22.30 &  1.00 \\[0.3em]
    Co  & $(3s3s \mid 3s3s)$  & 32.23 & 31.45 & -0.78 \\
    & $(3d3d \mid 3d3d)$  & 22.27 & 23.63 &  1.36 \\[0.3em]
    Ni  & $(3s3s \mid 3s3s)$  & 33.93 & 33.05 & -0.88 \\
    & $(3d3d \mid 3d3d)$  & 23.26 & 25.00 &  1.74 \\[0.3em]
    Cu  & $(3s3s \mid 3s3s)$  & 35.62 & 34.46 & -1.16 \\
    & $(3d3d \mid 3d3d)$  & 23.92 & 26.54 &  2.62 \\
    \hline 
    mean absolute difference & & & & 1.05 \\
        \hline\hline
    \end{tabular*}
\end{table*}

Table~\ref{tab:ae_coulomb_matrix_elements} indicates that the PAW formalism accurately reconstructs the all-electron Coulomb interaction. For the N atom, we compare the Coulomb matrix elements obtained using the bare Coulomb potential, $-Z/r$, in \textsc{Quantum ESPRESSO} with the corresponding PAW and NC results. The PAW values match closely the AE reference, in contrast to the NC ones. The effect of the all-electron reconstruction is even more evident for Fe, for which the Coulomb matrix element associated with the $3d$ orbitals is $22.30$~eV with PAW, compared with $21.30$~eV for the NC calculation. The corresponding all-electron value obtained with \textsc{PySCF} is also $22.30$~eV, in agreement with the PAW result.
We then assess the impact of the PAW all-electron reconstruction by comparing on-site Coulomb matrix elements obtained with NC pseudopotentials and the PAW formalism for transition-metal atoms. The results of Table~\ref{tab:coulomb_matrix_elements} show that the NC description deviates from the PAW values by up to $2.6$~eV for matrix elements involving the $3d$ channel. The discrepancy also increases across the transition-metal atoms, reaching its largest value for Cu, which highlights the importance of the PAW reconstruction for increasingly localized $3d$ states.
The mean absolute difference between PAW and NC amounts to approximately $1.05$~eV for the $3d$ and $3s$ matrix elements combined. In extended systems containing defects, such discrepancies may be partially reduced by the effect of electronic screening~\cite{aryasetiawan2004frequency}.
Nevertheless, these results demonstrate that the PAW reconstruction is important for obtaining quantitatively reliable local Coulomb interactions from plane-wave calculations and, therefore, for constructing accurate local Hamiltonians.

\subsection{Core-valence exchange interaction}
\begin{figure}
    \centering
        \includegraphics[width=\columnwidth]{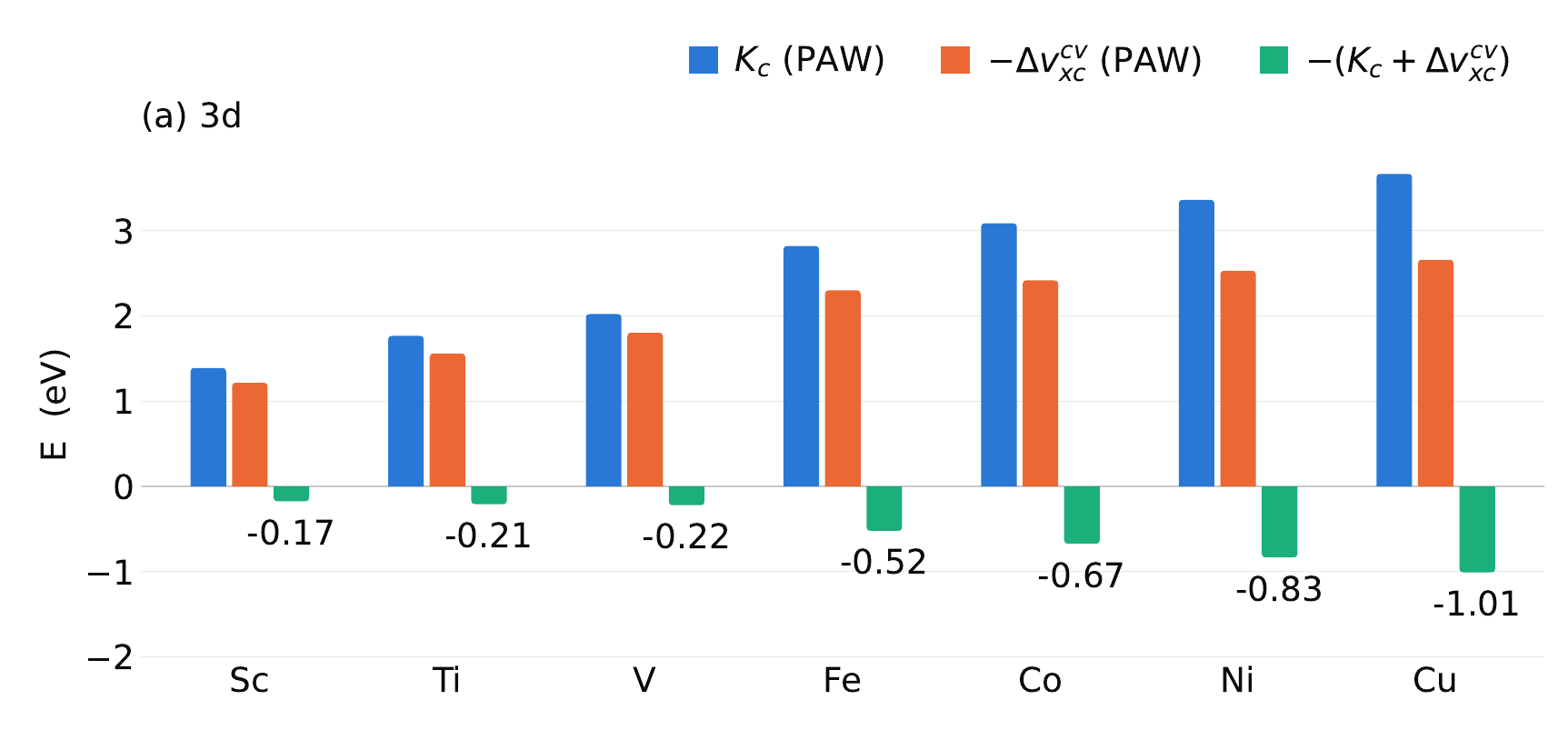}
        \includegraphics[width=\columnwidth]{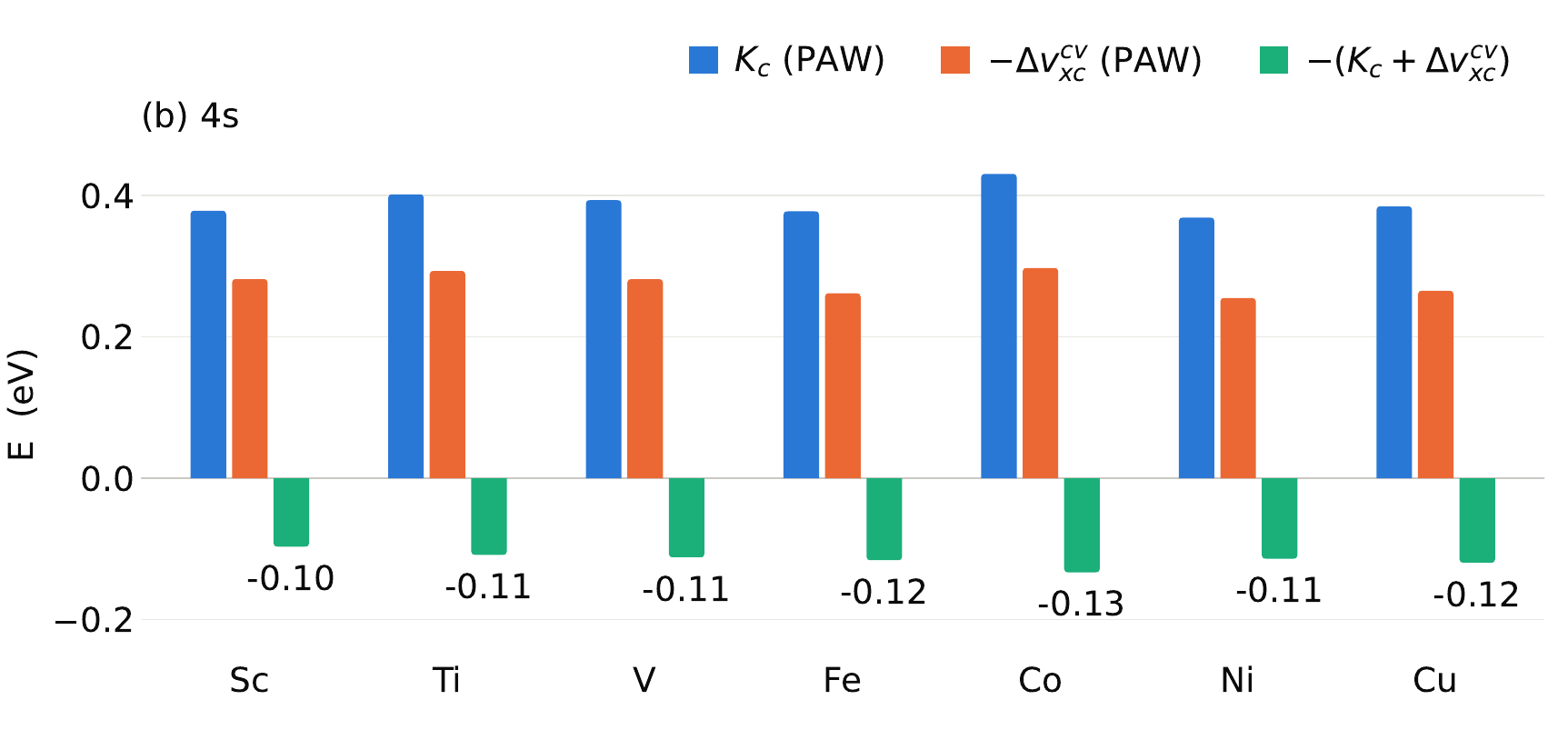}
    \caption{Frozen-core exchange $K_c$ and nonadditive exchange-correlation (XC) correction $-\Delta v_{\mathrm{xc}}^{cv}$, both evaluated with the PAW all-electron core density, for diagonal matrix elements of $3d$ and $4s$ orbitals in transition-metal atoms. The green bars give the net change in the one-body term when $\Delta v_{\mathrm{xc}}^{cv}$ is replaced by $K_c$, $-(K_c + \Delta v_{\mathrm{xc}}^{cv})$.}
    \label{fig:exchange-core}
\end{figure}

Figure~\ref{fig:exchange-core} compares the two treatments of core-valence exchange in the one-body term, Eq.~\eqref{eq:one_body_final}, the explicit frozen-core exchange $K_c$ and the nonadditive local correction $\Delta v_{\mathrm{xc}}^{cv}$ of Eq.~\eqref{eq:v_xc_nc}, both evaluated with the PAW all-electron core density as diagonal matrix elements on the $3d$ and $4s$ orbitals. The green bars, $-(K_c + \Delta v_{\mathrm{xc}}^{cv})$, therefore represent the change in the one-body term when the local approximation is replaced by the exact exchange. In every case, the local approximation recovers only part of the exact exchange and underestimates the core-valence interaction. For the diffuse $4s$ orbital, which overlaps weakly with the core, the discrepancy is small and nearly constant across the series ($-0.10$ to $-0.13$~eV). For the more compact $3d$ orbital, in contrast, it grows from $-0.17$~eV for Sc to $-1.01$~eV for Cu, following the contraction of the $3d$ shell with increasing nuclear charge. The resulting differential shift between the $3d$ and $4s$ levels reaches $\sim$0.9~eV for Cu. Since the transitions of Table~\ref{tab:tm_atomic_excitations} transfer one electron between the $4s$ and $3d$ shells, this differential shift is, to first order, the magnitude of the change in the excitation energy when $K_c$ is replaced by $\Delta v_{\mathrm{xc}}^{cv}$: from $0.08$~eV for Sc to $0.89$~eV for Cu, as Table~\ref{tab:tm_paw_core_exchange}, in Appendix~\ref{sec:core_valence_xc}, confirms. For the late transition metals both the explicit core-valence exchange and the all-electron reconstruction of the Coulomb matrix elements are needed. In Appendix~\ref{sec:core_valence_xc} we report the comparison of $\Delta v_{\mathrm{xc}}^{cv}$ with the PAW and with the NC core densities.

\subsection{Atomic excitation energies}

As a first validation of the proposed framework, we employ the constructed Hamiltonian to perform multireference calculations of excitation energies for isolated atoms. Table~\ref{tab:atomic_excitations} reports excitation energies obtained by diagonalizing the many-body Hamiltonian with the selected active space orbitals for some second-row atoms. We construct the Hamiltonian of Eq.~\eqref{eq:H_many} as described in Sec.~\ref{sec:method_ham}. Since the KS-DFT calculations employ frozen-core pseudopotentials, the Hamiltonian is restricted to the valence manifold, as in the CASCI method. For Be, the $1s$ orbital is frozen in the CASCI calculation. We considered second-row atoms sharing the same active space, which includes $2s$ and $2p$ orbitals. The selected manifold allows us to correctly describe the excitation energies listed in the table for Be, C, N, and O. The \textsc{PySCF} CASCI results obtained with an all-electron basis set (cc-pVQZ) are used as a reference for comparison with the plane-wave calculations. A very close agreement is found between the \textsc{PySCF} and QE PAW results for all transitions, with a mean absolute error (MAE) of $\approx 5$~meV. This agreement shows that, once the all-electron character is reconstructed through the PAW formalism, the plane-wave based Hamiltonian reproduces the same physics as the localized Gaussian-basis calculation for the cases considered. By contrast, the NC results are less accurate. The discrepancy is particularly pronounced for the Be ${}^1S \rightarrow {}^3P$ excitation, which has a difference of $0.69$~eV from the AE reference. This transition involves the promotion of an electron from the $2s$ to the $2p$ shell, while for the other atoms the excitations occur entirely within the $2p$ manifold. For C, N, and O atoms, the NC results are closer to the PAW and cc-pVQZ values, but they still do not provide the same systematic level of agreement. 

\begin{table*}[t]
    \centering
     \begin{threeparttable}
    \caption{Atomic excitation energies computed with the CASCI method for selected second-row atoms. The active space includes $2s$,$2p$ orbitals for all elements. We compare \textsc{PySCF} results obtained with the cc-pVQZ basis set against \textsc{Quantum ESPRESSO} plane-wave calculations performed using NC pseudopotentials and PAW datasets. The last two columns, $\Delta_{\mathrm{NC}}$ and $\Delta_{\mathrm{PAW}}$, show the difference of NC and PAW results with respect to \textsc{PySCF}. All energies are in eV.}
    \label{tab:atomic_excitations}
    \renewcommand{\arraystretch}{1.15}

   \begin{tabular*}{\textwidth}{@{\extracolsep{\fill}} llccccc}
 \hline\hline
 Atom & Transition & QE NC & QE PAW & \textsc{PySCF} & $\Delta_{\mathrm{NC}}$ & $\Delta_{\mathrm{PAW}}$ \\
 \hline
 Be & ${}^1S \rightarrow {}^3P$ & 3.42 & 2.73 & 2.73 & 0.69 & 0.00 \\
 C  & ${}^3P \rightarrow {}^1D$ & 1.57 & 1.55 & 1.53 & 0.04 & 0.02 \\
 N  & ${}^4S \rightarrow {}^2D$ & 2.91 & 2.83 & 2.83 & 0.08 & 0.00 \\
 O  & ${}^3P \rightarrow {}^1D$ & 2.28 & 2.19 & 2.19 & 0.09 & 0.00 \\
 \hline
 MAE & & & & & 0.23 & 0.005 \\
 \hline\hline
\end{tabular*}
\end{threeparttable}
\end{table*}

\begin{figure}
    \centering
    \includegraphics[width=\columnwidth]{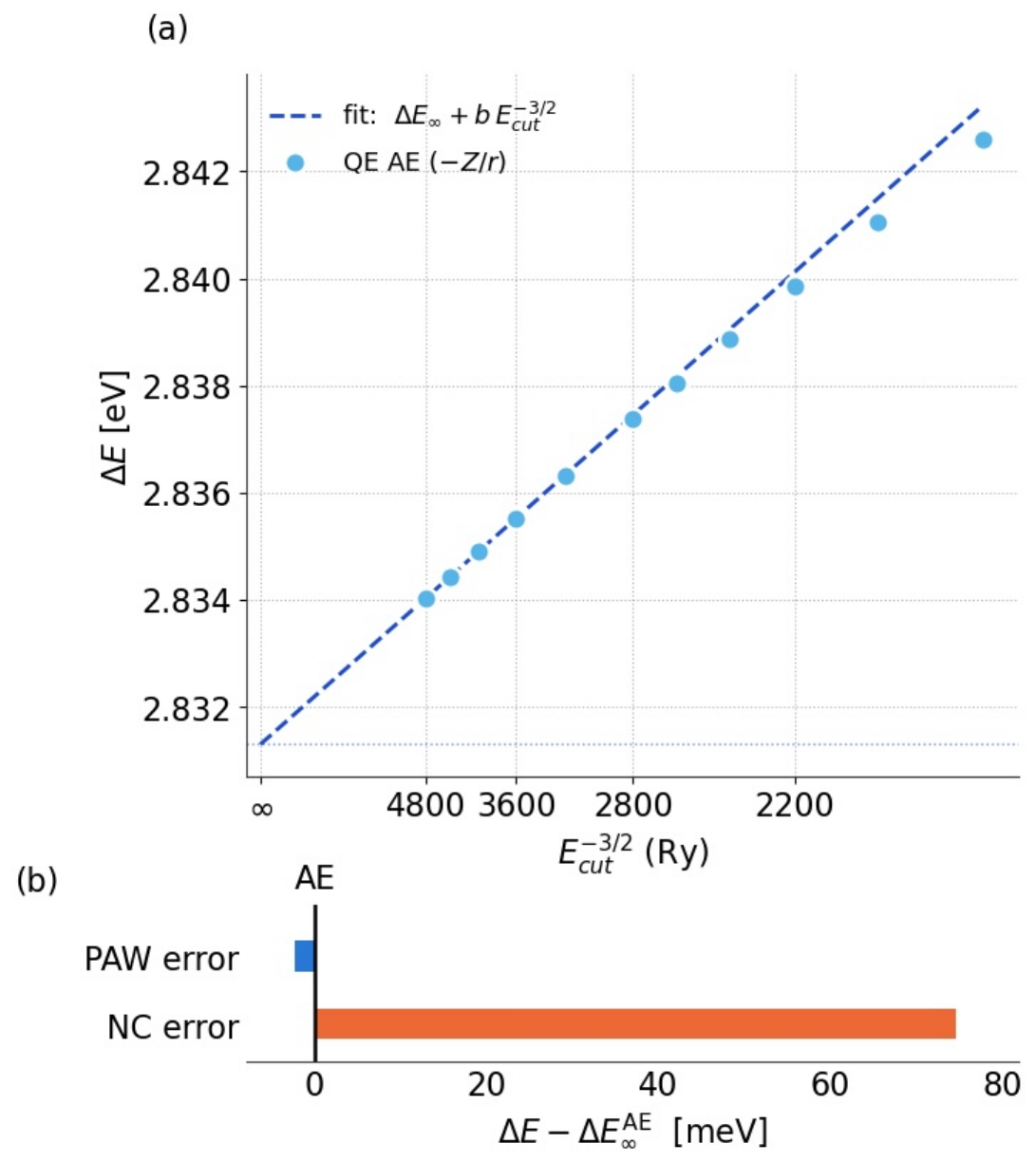}
    \caption{(a) Convergence of the first excitation energy of the N atom, $\Delta E$, as a function of the plane-wave kinetic-energy cutoff $E_{\mathrm{cut}}$, plotted on a $E^{-3/2}_{\mathrm{cut}}$ axis. The DFT calculations done with QE use a bare Coulomb potential $-Z/r$. The dashed line is a fit of the results to $\Delta E_\infty + b\,E_{\mathrm{cut}}^{-3/2}$. The fit is computed using only the last five values at high cutoffs. (b) Deviation of the PAW and NC results from the extrapolated value, using the fit, of the all-electron reference. PAW reproduces the extrapolated all-electron excitation energy to $-2.4$~meV, whereas the NC pseudopotential deviates by $+74.7$~meV.}
    \label{fig:N_ae_conv}
\end{figure}

\begin{table*}[!t]
    \centering
    \begin{threeparttable}
    \caption{Atomic excitation energies computed with the CASCI method for selected transition-metal atoms. The active space includes $3d,4s$ orbitals for all atoms. For Mo the active space consists of $4d,5s$ orbitals. We compare \textsc{PySCF} results obtained with the cc-pVQZ-DK basis set against \textsc{Quantum ESPRESSO} plane-wave calculations performed using NC pseudopotentials and PAW datasets. The negative sign in the energy means that the method predicts the opposite transition. The last two columns, $\Delta_{\mathrm{NC}}$ and $\Delta_{\mathrm{PAW}}$, show the difference of NC and PAW results with respect to \textsc{PySCF}. All energies are in eV. }
    \label{tab:tm_atomic_excitations}

    \renewcommand{\arraystretch}{1.15}
    \setlength{\tabcolsep}{6pt}

    \begin{tabular*}{\textwidth}{@{\extracolsep{\fill}} llccccc}
    \hline\hline
    Atom & Transition & QE NC & QE PAW & \textsc{PySCF} & $\Delta_{\mathrm{NC}}$ & $\Delta_{\mathrm{PAW}}$ \\
    \hline
    Sc & ${}^2D \rightarrow {}^4F$ & $1.92$  & $2.11$  & $2.10$  & $-0.18$ & $0.01$  \\
    Ti & ${}^3F \rightarrow {}^5F$ & $1.38$  & $1.66$  & $1.67$  & $-0.29$ & $-0.01$ \\
    V  & ${}^4F \rightarrow {}^6D$ & $0.03$  & $0.35$  & $0.35$  & $-0.32$ & $0.00$  \\
    Fe & ${}^5D \rightarrow {}^5F$ & $-0.82$ & $-0.98$ & $-1.00$ & $0.18$  & $0.02$  \\
    Co & ${}^4F \rightarrow {}^4F$ & $-1.88$ & $-2.20$ & $-2.23$ & $0.35$ & $0.03$ \\
    Ni & ${}^3F \rightarrow {}^3D$ & $-2.92$ & $-3.43$ & $-3.45$ & $0.53$  & $0.02$  \\
    Cu & ${}^2S \rightarrow {}^2D$ & $4.17$  & $5.31$  & $5.30$  & $-1.13$ & $0.01$  \\
    Mo & ${}^7S \rightarrow {}^5S$ & $2.36$  & $2.42$  & $2.42$  & $-0.06$ & $0.00$  \\
    \hline
    MAE & & & & & $0.38$ & $0.01$ \\
    \hline\hline
\end{tabular*}

    \end{threeparttable}
\end{table*}

As an additional validation of the PAW all-electron reconstruction, we compute the excitation energy of the nitrogen atom using the all-electron Coulomb potential, $-Z/r$, where $Z=7$ in this case. Fig.~\ref{fig:N_ae_conv} shows the convergence of the excitation energy with respect to the plane-wave cutoff energy. Due to the high computational cost of the all-electron calculation in a plane-wave basis with a supercell, cutoff energies up to $E_{\mathrm{cut}} = 4800$~Ry were considered. We extrapolate the results to the infinite-cutoff limit by assuming that the plane-wave truncation error decays as $E_{\mathrm{cut}}^{-3/2}$. This asymptotic behavior originates from the nuclear cusp in the all-electron orbitals induced by the bare Coulomb interaction $-Z/r$~\cite{kato1957,dupuy2019discretization}. We use only the five highest cutoff values to fit the curve in order to mimic the high kinetic energy behavior. The extrapolated value, $\Delta E = 2.8313$~eV, is in excellent agreement with the PAW result of $\Delta E = 2.8289$~eV, with an error of $2.4$~meV. This agreement provides further evidence that the PAW reconstruction accurately reproduces the corresponding all-electron limit.

Moving to more complex cases, Table~\ref{tab:tm_atomic_excitations} reports CASCI excitation energies for selected transition-metal atoms obtained using an active space composed of the $3d$ and $4s$ orbitals. The transition $4s^2 3d^{m-2} \rightarrow 4s^1 3d^{m-1}$ corresponds to promoting one electron from the $4s$ to the $3d$ shell; for Cu, the transition occurs in the opposite direction. The plane-wave NC and PAW results are compared with all-electron \textsc{PySCF} calculations performed with the cc-pVQZ-DK basis set using the same active space. The QE PAW excitation energies agree with the all-electron CASCI values to within $0.03$~eV for every atom considered, with a mean absolute error of $\approx0.01$~eV. We note that, for late transition-metal atoms, the present CASCI treatment is insufficient to reproduce the correct excitation energies and state ordering~\cite{mrci2006,nist_asd}. This is evident from Table~\ref{tab:tm_pyscf_experiment}, where experimental values are reported for comparison. In particular, for Fe and Co CASCI predicts an inversion of the two states, as reflected by the negative excitation energies. Achieving quantitative agreement with the experiment requires a more complete treatment of dynamical correlation and orbital relaxation, as provided by multireference configuration interaction (MRCI) methods or coupled-cluster approaches~\cite{mrci2006}. Such higher-level treatments lie beyond the scope of the present work.
The NC results exhibit systematically larger deviations from the all-electron reference, with a mean absolute error of $\approx0.38$~eV, one order of magnitude larger than the PAW one. The discrepancy is $0.18$~eV for Sc, increases to $0.32$~eV for V, and reaches $0.53$~eV for Ni and $1.13$~eV for Cu. For Mo, the NC error is smaller ($0.06$~eV), since the transition involves a spin flip within the same electronic configuration. As discussed in Sec.~\ref{sec:one_body}, in the PAW Hamiltonian, the core-valence exchange contribution is evaluated explicitly using the all-electron frozen-core orbitals [Eq.~\eqref{eq:exch_int}], whereas in the NC Hamiltonian it is represented by the approximate local exchange-correlation correction of Eq.~\eqref{eq:v_xc_nc}. Together with the reconstruction of the all-electron valence orbitals inside the augmentation spheres, this explicit treatment allows the PAW Hamiltonian to reproduce the all-electron CASCI excitation energies across the considered transition-metal series. The NC deviations reflect both the absence of an all-electron reconstruction and the approximate treatment of core-valence exchange. To separate the two effects, we report in Table~\ref{tab:tm_paw_core_exchange} in Appendix~\ref{sec:core_valence_xc} PAW results in which $K_c$ is replaced by $\Delta v_{\mathrm{xc}}^{cv}$ evaluated on the PAW core density, with the same Coulomb matrix elements. The mean absolute error is then $0.36$~eV, comparable to the NC one: the error is higher for heavier atoms Fe-Cu, where only the explicit $K_c$ removes it. For C, N, O and Mo no electron is transferred between shells, and Be has no frozen core ($1s$ is treated as valence), so the core-valence one-body term has no effect on the excitation energy. However, for $3d$ transition metals, this term has an effect which is almost the same as the Coulomb interaction, increasing for elements with more filled d shell, as we see in Fig.~\ref{fig:exchange-core}. More details on the value of core-valence terms for PAW and NC are in Appendix~\ref{sec:core_valence_xc}. Overall, the results show that PAW yields an effective Hamiltonian in close agreement with the \textsc{PySCF} CASCI reference, while NC pseudopotentials introduce larger errors. 

\begin{table}[b]
    \centering
    \begin{threeparttable}
    \caption{
        Comparison of \textsc{PySCF} CASCI excitation energies with
        experiment for selected transition-metal atoms. Experimental
        values for Sc-Cu are the $j$-averaged values reported in
        Ref.~\cite{simula2025transcorrelated}, based on the experimental
        compilation used by Balabanov and Peterson~\cite{mrci2006}.
        The Mo value is taken from the NIST Atomic Spectra
        Database~\cite{nist_asd}. All energies are in eV.
    }
    \label{tab:tm_pyscf_experiment}

    \renewcommand{\arraystretch}{1.15}
    \setlength{\tabcolsep}{8pt}

    \begin{tabular*}{\columnwidth}{
        @{\extracolsep{\fill}} llcc
    }
        \hline\hline
        Atom & Transition & \textsc{PySCF} & Exp. \\
        \hline
        Sc & ${}^2D \rightarrow {}^4F$ &  2.10 &  1.43 \\
        Ti & ${}^3F \rightarrow {}^5F$ &  1.67 &  0.81 \\
        V  & ${}^4F \rightarrow {}^6D$ &  0.35 &  0.25 \\
        Fe & ${}^5D \rightarrow {}^5F$ & -1.00 &  0.88 \\
        Co & ${}^4F \rightarrow {}^4F$ & -2.23 &  0.42 \\
        Ni & ${}^3F \rightarrow {}^3D$ & -3.45 & -0.03 \\
        Cu & ${}^2S \rightarrow {}^2D$ &  5.30 &  1.49 \\
        Mo & ${}^7S \rightarrow {}^5S$ &  2.42 &  1.34 \\
        \hline\hline
    \end{tabular*}
    \end{threeparttable}
\end{table}

\subsection{Excitation energies of diatomic molecules}
\label{sec:molecules}
To validate the framework beyond isolated atoms, we compute vertical excitation energies for three diatomic molecules at their experimental bond lengths~\cite{huber1979constants}: O$_2$ (${}^3\Sigma_g^- \rightarrow {}^1\Delta_g$, $1.208~\mathrm{\AA}$), NH (${}^3\Sigma^- \rightarrow {}^1\Delta$, $1.036~\mathrm{\AA}$), and the closed-shell transition-metal hydride CuH (${}^1\Sigma^+ \rightarrow {}^3\Sigma^+$, $1.463~\mathrm{\AA}$). For O$_2$ and NH, matrix elements are evaluated in an MLWF basis with a CAS(2e, 2o) active space spanning the two singly occupied $\pi$ orbitals and all remaining occupied valence orbitals held inactive; all-electron \textsc{PySCF} CASCI references are computed from unrestricted PBE orbitals using the aug-cc-pV5Z basis set~\cite{dunning1989gaussian,kendall1992electron}. For CuH, matrix elements are evaluated directly in the KS orbital basis without a Wannier rotation, using a CAS(12e, 7o) active space comprising the $\sigma$ bond, the five Cu $3d$ orbitals, and the empty $\sigma^*$ orbital, with the $3s$ and $3p$ shells kept inactive; the \textsc{PySCF} reference employs scalar-relativistic PBE orbitals and the aug-cc-pVQZ-DK basis set. As summarized in Table~\ref{tab:molecules}, the PAW Hamiltonian reproduces the all-electron references to within $2$~meV for O$_2$ and NH and $8$~meV for CuH, whereas the NC pseudopotentials overestimate the O$_2$ and NH excitations by $\sim 50$~meV and underestimate that of CuH by $117$~meV. These results confirm that the PAW all-electron reconstruction retains its atomic-level accuracy in multi-atom systems where the molecular orbitals span multiple augmentation spheres.

\begin{table*}[t]
    \centering
    \caption{Vertical excitation energies of O$_2$ and NH computed with CASCI(2e, 2o) in the $\pi$ orbital manifold, and of CuH computed with CASCI(12e, 7o). \textsc{PySCF} reference values are obtained with the aug-cc-pV5Z basis set, and with aug-cc-pVQZ-DK for CuH. The last two columns, $\Delta_{\mathrm{NC}}$ and $\Delta_{\mathrm{PAW}}$, report the deviations of the NC and PAW results from \textsc{PySCF}. Excitation energies are in eV and differences in meV.}
    \label{tab:molecules}
    \renewcommand{\arraystretch}{1.15}
    \begin{tabular*}{\textwidth}{@{\extracolsep{\fill}} llccccc}
    \hline\hline
    Molecule & Transition & QE NC (eV) & QE PAW (eV) & \textsc{PySCF} (eV) & $\Delta_{\mathrm{NC}}$ (meV) & $\Delta_{\mathrm{PAW}}$ (meV) \\
    \hline
    O$_2$ & ${}^3\Sigma_g^- \rightarrow {}^1\Delta_g$ & 1.327 & 1.273 & 1.274 & 53 & $-0.7$ \\
    NH & ${}^3\Sigma^- \rightarrow {}^1\Delta$ & 1.867 & 1.817 & 1.818 & 48 & $-1.4$ \\
    CuH & ${}^1\Sigma^+ \rightarrow {}^3\Sigma^+$ & 3.098 & 3.207 & 3.215 & $-117$ & $-7.9$ \\
    \hline
    MAE & & & & & 73 & 3.3 \\
    \hline\hline
    \end{tabular*}
\end{table*}
\section{Numerical Details}
\label{sec:numerical}
All KS-DFT calculations are performed with the PBE functional~\cite{perdew1996} using the PWscf code of the \textsc{Quantum ESPRESSO} distribution (version 7.4.1)~\cite{giannozzi_quantum_2009}. For single atom calculations, we use the $\Gamma$ point only and a cubic supercell sufficiently large to eliminate spurious interactions between periodic images. All quantities reported here, including Coulomb integrals and excitation energies, are converged with respect to the supercell size. The corresponding convergence plots are reported in \appsec{sec:conv_supercell}. The cubic supercell size for all atoms is $24~\mathrm{\AA}$, which is sufficiently converged. 
The DFT calculations involving second-row atoms are performed using fixed occupations and fixed spin polarization. This choice enables a direct comparison with the corresponding \textsc{PySCF} calculations, which are performed starting from a fixed spin. For the $3d$ transition-metal atoms, calculations are performed with a Gaussian smearing of $0.01$ Ry, except for Fe ($0.02$ Ry). The same smearing widths are applied in the \textsc{PySCF} calculations. In the spin-polarized calculations (C, N, O, Mo, O$_2$, and NH), we build the orbitals and the matrix elements from the spin-up KS states and use the same spatial orbitals for both spin channels of the Hamiltonian. Be and the $3d$ transition-metal atoms are computed without spin polarization. All calculations, except the all-electron ones, are carried out using a plane-wave kinetic-energy cutoff of $100$ Ry, which is sufficient to converge all quantities considered in this work. For PAW calculations, the charge-density cutoff is set to ten times the wavefunction cutoff, corresponding to $1000$ Ry. Optimized norm conserving pseudopotentials~\cite{hamann_optimized_2013} (PBE standard-precision, nc-sr-04) are taken from the \textsc{PseudoDojo} library~\cite{van_setten_pseudodojo_2018}, whereas PAW datasets are taken from the \textsc{PSlibrary}~\cite{pslibrary}. Both sets are scalar relativistic.
To generate the one-body and two-body matrix elements, we use a new \QE executable, \textsc{two\_body.x}, which will be made publicly available as a part of the \textsc{Quantum ESPRESSO} distribution. The construction and diagonalization of the local Hamiltonian are performed using the full configuration interaction (FCI) solver implemented in \textsc{PySCF}~\cite{sun2020pyscf}. The roots are assigned to atomic terms by their degeneracy, $2L+1$ in a given $S_z$ sector.
In the present work, the active space is constructed from ortho-atomic orbitals obtained by projection onto the KS subspace. This basis is well suited for the isolated atoms considered in the benchmark calculations.
Starting from the atomic pseudo-orbitals $\{\ket{\chi_n}\}$ of the pseudopotential dataset, we first orthonormalize them with respect to the PAW overlap operator
$\hat{S} = 1 + \sum_{lm} \ket{\beta_l} q_{lm} \bra{\beta_m}$, where
$q_{lm} = \braket{\phi_l}{\phi_m} - \braket*{\tilde{\phi}_l}{\tilde{\phi}_m}$:
$\ket{\bar{\chi}_n} = \sum_m \ket{\chi_m} (O^{-1/2})_{mn}$, with
$O_{mn} = \mel*{\chi_m}{\hat{S}}{\chi_n}$.
We then project them onto the KS states,
$A^{\kp}_{mn} = \mel*{\tilde{\psi}_{m\kp}}{\hat{S}}{\bar{\chi}_n}$,
and obtain the rotation matrix of Eq.~\eqref{eq:wannier} as
$U^{\kp} = A^{\kp} (A^{\kp\dagger} A^{\kp})^{-1/2}$.
The number of KS states equals the number of orbitals, so $U^{\kp}$ is unitary. The KS pseudo wavefunctions are orthonormal with respect to $\hat{S}$, so the rotated orbitals satisfy
$\mel*{\tilde{\psi}_{\alpha\kp}}{\hat{S}}{\tilde{\psi}_{\gamma\kp}} = \delta_{\alpha\gamma}$,
which is the orthonormality of the corresponding all-electron orbitals. The resulting orthonormal orbitals define the correlated active space used for the atoms. They are generated with \textsc{Wannier90}~\cite{pizzi2020wannier90} (version 3.1.0), without a localization step. For all second-row atoms, the \textsc{PySCF} calculations are performed using the cc-pVQZ basis set~\cite{dunning1989gaussian}, after verifying convergence with respect to the basis set size. For transition-metal atoms, scalar-relativistic effects are included through the spin-free exact two-component (X2C) Hamiltonian, and the corresponding relativistically contracted cc-pVQZ-DK basis set~\cite{balabanov2005systematically} is employed. The CASCI calculations in \textsc{PySCF} start from KS-DFT orbitals computed with the PBE functional~\cite{perdew1996}, in order to guarantee the same starting point.
The diatomic molecules are computed with the same numerical settings as the isolated atoms.

\section{Conclusions}

In this work, we develop a framework for constructing local many-body Hamiltonians directly from plane-wave KS-DFT calculations using Wannier functions within the PAW formalism. The motivation for this work stems from quantum embedding approaches, where an accurate local Hamiltonian is required to describe correlated subspaces with multireference character embedded in an extended crystalline environment~\cite{ale2026, ma2021quantum, Chen_2025, knizia2012density, sun2016quantum}. To this end, we derive the one-body and two-body matrix elements in a localized Wannier basis directly from plane-wave DFT calculations within the PAW formalism. Using this method, we compute excitation energies of the atomic benchmarks with a multireference treatment, in a localized subspace represented by ortho-atomic orbitals. 
Our results in Tables~\ref{tab:ae_coulomb_matrix_elements} and~\ref{tab:coulomb_matrix_elements} demonstrate that the accurate evaluation of local Coulomb matrix elements requires the all-electron reconstruction provided by the PAW formalism. Norm conserving pseudopotentials do not, in general, preserve the all-electron radial shape and nodal structure of the wavefunctions inside the core region, leading to differences in the local Coulomb interaction of up to $2.6$~eV and mean absolute differences of $1.05$~eV for $3d$ and $3s$ channels of transition-metal atoms. These differences can substantially affect the quality of the effective many-body Hamiltonian and the resulting excitation energies. As shown in Table~\ref{tab:atomic_excitations} for second-row atoms, the PAW Hamiltonian reproduces all-electron CASCI excitation energies to within $\sim 0.02$~eV. In Fig.~\ref{fig:N_ae_conv}, by performing an explicit all-electron plane-wave calculation for the nitrogen atom, we obtain an extrapolated excitation energy of $2.8313$~eV. This energy is in excellent agreement with the PAW result of $2.8289$~eV. For the transition-metal atoms (Table~\ref{tab:tm_atomic_excitations}), explicit core-valence exchange is also crucial alongside the all-electron Coulomb reconstruction (Table~\ref{tab:tm_paw_core_exchange}). Together, both contributions enable the PAW Hamiltonian to reproduce the all-electron cc-pVQZ-DK CASCI references to within $0.03$~eV across all transition metals (MAE of $0.01$~eV). This accuracy extends to the diatomic molecules (Table~\ref{tab:molecules}), where PAW reduces the error by one to two orders of magnitude compared with NC pseudopotentials. Overall, these results establish that the PAW all-electron reconstruction is essential for obtaining quantitatively reliable local Coulomb interactions from plane-wave calculations and for constructing accurate local many-body Hamiltonians. The methodology presented here provides a robust foundation for future quantum embedding calculations in defect systems, where the local Hamiltonian can be naturally combined with an embedding potential describing the interaction between the correlated subspace and the surrounding crystalline environment. 

\appendix
\ifappmain 
\section{Active space construction}
\label{app:active_space}

For each atom, the orbital space is partitioned into pseudopotential-core,
inactive, and active orbitals, as summarized in Table~\ref{tab:partition}.
The active space is constructed from ortho-atomic orbitals obtained by projecting the atomic orbitals of the pseudopotential dataset onto the KS subspace and L\"owdin-orthonormalizing the resulting functions~\cite{lowdin1950nonorthogonality}, as described in Sec.~\ref{sec:numerical}. For Be, C, N, and O, the active space contains the $2s$ and $2p$ orbitals, while for the $3d$ transition-metal atoms it contains the $3d$ and $4s$ orbitals; for Mo, the corresponding $4d$ and $5s$ orbitals are used. The same active spaces are adopted in the all-electron \textsc{PySCF} CASCI reference calculations.
Orbitals belonging to the pseudopotential core are absent from the KS calculation. Their effect on the explicitly treated electrons enters through the ionic potential $v_{\rm ext}[n_{Zc}]$ in Eqs.~(\ref{eq:one_body}) and (\ref{eq:one_body2}), which contains the nuclear attraction and the Hartree potential of the frozen core, together with the core-valence exchange contribution. The latter is treated explicitly through $K^c$ in Eq.~(\ref{eq:exch_int}) for PAW, and approximately through $\Delta v^{cv}_{\mathrm{xc}}$ in Eq.~(\ref{eq:v_xc_nc}) for NC
pseudopotentials.

Orbitals that are explicitly present in the KS calculation but lie outside
the active space are treated as doubly occupied inactive orbitals. This
applies, in particular, to the $3s$ and $3p$ semicore shells of the
transition-metal atoms and to the $4s$ and $4p$ shells of Mo. The one- and
two-body matrix elements are therefore evaluated over the complete set of
explicitly treated orbitals, including both inactive and active states, and
passed to the CASCI driver of \textsc{PySCF}. The Coulomb and exchange interactions
between inactive and active electrons are then folded into the effective
active-space one-body operator,
\begin{equation}
h^{\rm eff}_{\gamma\delta}
=
h_{\gamma\delta}
+
\sum_{i\in\mathrm{inactive}}
\left(
V^{\delta i}_{\gamma i}
-
V^{i\delta}_{\gamma i}
\right),
\label{eq:heff}
\end{equation}
where the indices refer to spin orbitals. The constant contribution from the
inactive electrons does not depend on the active-space configuration and
therefore cancels in excitation energies. The Hamiltonian defined by
$h^{\rm eff}_{\gamma\delta}$ and the active-space block of the two-body
interaction is subsequently diagonalized with the FCI solver. In this way,
the PAW all-electron reconstruction enters both active-active and
inactive-active interactions, including, for example, the $3s$-$3d$ and
$3p$-$3d$ Coulomb and exchange matrix elements.

In the all-electron \textsc{PySCF} reference calculations, all shells below the active
space are treated explicitly as inactive orbitals. The QE and \textsc{PySCF}
calculations therefore use the same active space and the same treatment of
explicit inactive states, while the deepest shells are represented either by
the pseudopotential core in QE or by explicit inactive orbitals in \textsc{PySCF}.
For Be, the $1s$ shell is explicit and inactive for both the NC and the PAW
datasets ($Z_v = 4$). Similarly, in the
all-electron plane-wave calculation of N using the bare $-Z/r$ potential, the
$1s$ shell is treated explicitly as inactive.

\begin{table*}[t]
\caption{Partitioning of the orbital space for the atoms considered in this
work. Frozen orbitals belong to the pseudopotential core, inactive
orbitals are explicitly present in the KS calculation but remain doubly
occupied in the CASCI calculation, and active orbitals define the complete active space. $Z_v$ denotes the number of electrons treated
explicitly in the KS calculation and $N_{\rm act}$ the number of active
electrons.}
\label{tab:partition}
\centering
\begin{tabular*}{\textwidth}{@{\extracolsep{\fill}} llcllll}
\hline\hline
Atom & $Z_v$ & Frozen (PP core) & Inactive & Active & CAS & $N_{\rm act}$ \\
\hline
Be &  4  & -           & $1s$     & $2s\,2p$ & (2e, 4o)  & 2  \\
C  &  4  & $1s$         & -       & $2s\,2p$ & (4e, 4o)  & 4  \\
N  &  5  & $1s$         & -       & $2s\,2p$ & (5e, 4o)  & 5  \\
O  &  6  & $1s$         & -       & $2s\,2p$ & (6e, 4o)  & 6  \\
\hline
Sc &  11 & $1s\,2s\,2p$ & $3s\,3p$ & $3d\,4s$ & (3e, 6o)  & 3  \\
Ti &  12 & $1s\,2s\,2p$ & $3s\,3p$ & $3d\,4s$ & (4e, 6o)  & 4  \\
V  &  13 & $1s\,2s\,2p$ & $3s\,3p$ & $3d\,4s$ & (5e, 6o)  & 5  \\
Fe &  16 & $1s\,2s\,2p$ & $3s\,3p$ & $3d\,4s$ & (8e, 6o)  & 8  \\
Co & 17 & $1s\,2s\,2p$ & $3s\,3p$ & $3d\,4s$ & (9e, 6o)  & 9  \\
Ni &  18 & $1s\,2s\,2p$ & $3s\,3p$ & $3d\,4s$ & (10e, 6o) & 10 \\
Cu &  19 & $1s\,2s\,2p$ & $3s\,3p$ & $3d\,4s$ & (11e, 6o) & 11 \\
Mo &  14 & [Ar]$\,3d$   & $4s\,4p$ & $4d\,5s$ & (6e, 6o)  & 6  \\
\hline\hline
\end{tabular*}
\end{table*}

\section{Core-valence exchange-correlation interaction}
\label{sec:core_valence_xc}

In the frozen-core approximation, the electronic density is separated into a valence contribution, $n_v$, and a fixed core contribution, $n_c$. The exchange-correlation energy is a nonlinear functional of the total density and therefore does not generally satisfy
\begin{equation}
E_{\mathrm{xc}}[n_v+n_c] = E_{\mathrm{xc}}[n_v]+E_{\mathrm{xc}}[n_c].
\end{equation}
The nonadditive core-valence exchange-correlation energy can consequently
be defined as
\begin{equation}
E_{\mathrm{xc}}^{cv}[n_v;n_c]
=
E_{\mathrm{xc}}[n_v+n_c]
-
E_{\mathrm{xc}}[n_v]
-
E_{\mathrm{xc}}[n_c].
\label{eq:cv_xc_energy}
\end{equation}
Taking the derivative with respect to the valence density gives
\begin{align}
\Delta v_{\mathrm{xc}}^{cv}(\pos)
&=
\frac{\delta E_{\mathrm{xc}}^{cv}}
     {\delta n_v(\pos)}
\nonumber\\
&=
v_{\mathrm{xc}}[n_v+n_c](\pos)
-
v_{\mathrm{xc}}[n_v](\pos).
\label{eq:cv_xc_potential}
\end{align}
For NC pseudopotentials, Eq.~\eqref{eq:cv_xc_potential} is evaluated with the pseudized core density $\tilde{n}_c$ and the reference valence density $n_v^{0}$ of the self-consistent DFT calculation, which gives Eq.~\eqref{eq:v_xc_nc}. Once evaluated at \(n_v^{0}\),
Eq.~\eqref{eq:v_xc_nc} defines a fixed local contribution to the one-body operator. 
We emphasize that
\begin{equation}
\Delta v_{\mathrm{xc}}^{cv}
\neq
v_{\mathrm{xc}}[\tilde{n}_c]
\end{equation}
in general. The latter is the exchange-correlation potential of the isolated pseudized core density, whereas Eq.~\eqref{eq:v_xc_nc} is the nonadditive change in the valence exchange-correlation potential caused by including the frozen core. This distinction follows directly from the nonlinearity of \(E_{\mathrm{xc}}\). In Fig.~\ref{fig:vxc_paw_nc} we report the value of the core-valence exchange term using this approximation with PAW datasets and NC pseudopotentials. For the $3d$ orbitals, $-\Delta v_{\mathrm{xc}}^{cv}$ grows from $1.22$~eV (Sc) to $2.66$~eV (Cu) with the PAW core density, but is only $0.26$--$0.71$~eV with the NC one ($1.52$~eV for Co, whose pseudopotential has a larger partial core). The NC core density is pseudized inside the core radius, where the $3d$ orbitals are localized; the rest of the core-valence interaction is included in the ionic pseudopotential. For the diffuse $4s$ orbital the two values are small ($0.1$--$0.4$~eV) and differ by less than $0.2$~eV.

\begin{figure}
    \centering
        \includegraphics[width=\columnwidth]{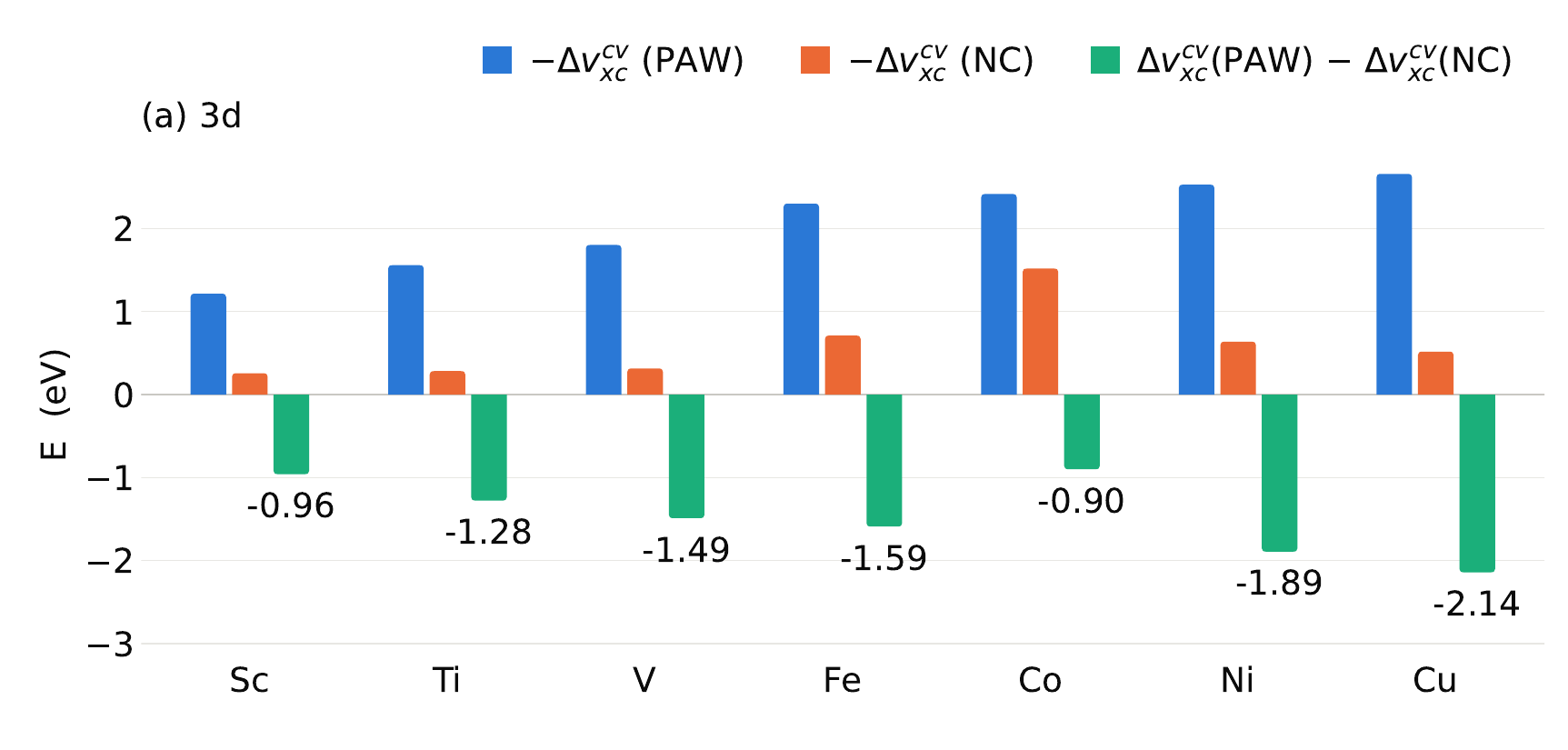}
        \includegraphics[width=\columnwidth]{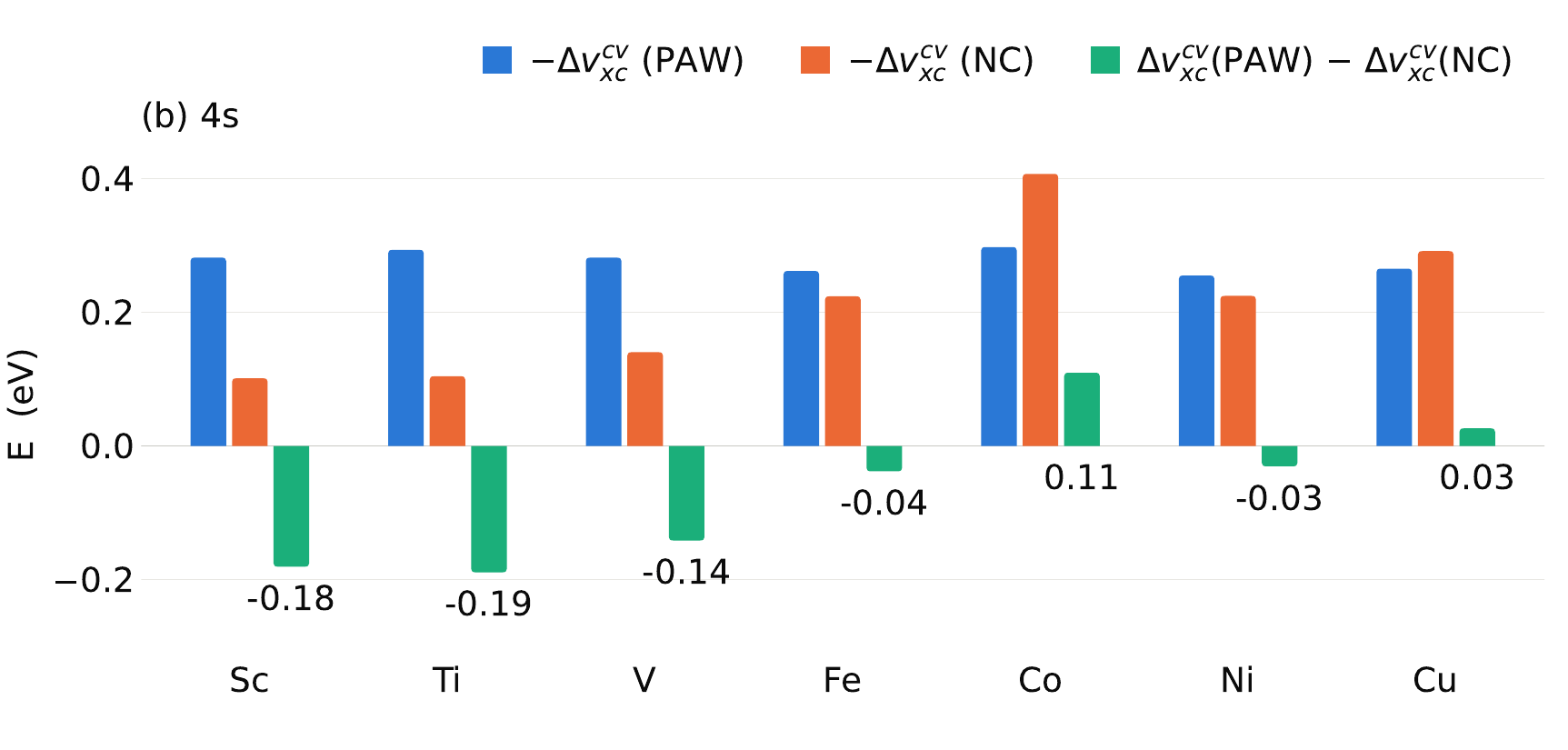}
    \caption{Frozen-core nonadditive XC correction $-\Delta v_{\mathrm{xc}}^{cv}$ evaluated with the PAW all-electron core density, Eq.~\eqref{eq:cv_xc_potential}, and with the NC pseudized core density, Eq.~\eqref{eq:v_xc_nc}, for diagonal matrix elements of $3d$ and $4s$ orbitals in transition-metal atoms. The green bars give their difference, $\Delta v_{\mathrm{xc}}^{cv}(\mathrm{PAW}) - \Delta v_{\mathrm{xc}}^{cv}(\mathrm{NC})$.}
    \label{fig:vxc_paw_nc}
\end{figure}

\begin{table*}[!t]
    \centering
    \begin{threeparttable}
    \caption{Atomic excitation energies of Table~\ref{tab:tm_atomic_excitations} computed with PAW datasets using the core-valence exchange $K_c$, and with $K_c$ replaced by the local correction $\Delta v_{\mathrm{xc}}^{cv}$ evaluated on the PAW core density (same two-body integrals), compared with \textsc{PySCF}. All energies are in eV.}
    \label{tab:tm_paw_core_exchange}

    \renewcommand{\arraystretch}{1.15}
    \setlength{\tabcolsep}{6pt}

    \begin{tabular*}{\textwidth}{@{\extracolsep{\fill}} llccccc}
    \hline\hline
    Atom & Transition & QE PAW ($\Delta v_{\mathrm{xc}}^{cv}$) & QE PAW ($K_c$) & \textsc{PySCF} & $\Delta_{\mathrm{PAW}(\Delta v_{\mathrm{xc}}^{cv})}$ & $\Delta_{\mathrm{PAW}(K_c)}$ \\
    \hline
    Sc & ${}^2D \rightarrow {}^4F$ & $2.18$  & $2.11$  & $2.10$  & $0.08$  & $0.01$  \\
    Ti & ${}^3F \rightarrow {}^5F$ & $1.76$  & $1.66$  & $1.67$  & $0.09$  & $-0.01$ \\
    V  & ${}^4F \rightarrow {}^6D$ & $0.46$  & $0.35$  & $0.35$  & $0.11$  & $0.00$  \\
    Fe & ${}^5D \rightarrow {}^5F$ & $-0.58$ & $-0.98$ & $-1.00$ & $0.42$  & $0.02$  \\
    Co & ${}^4F \rightarrow {}^4F$ & $-1.66$ & $-2.20$ & $-2.23$ & $0.57$ & $0.03$ \\
    Ni & ${}^3F \rightarrow {}^3D$ & $-2.71$ & $-3.43$ & $-3.45$ & $0.74$  & $0.02$  \\
    Cu & ${}^2S \rightarrow {}^2D$ & $4.42$  & $5.31$  & $5.30$  & $-0.88$ & $0.01$  \\
    Mo & ${}^7S \rightarrow {}^5S$ & $2.42$  & $2.42$\tnote{a} & $2.42$ & $0.00$ & $0.00$\tnote{a} \\
    \hline
    MAE & & & & & $0.36$ & $0.01$ \\
    \hline\hline
    \end{tabular*}
    \begin{tablenotes}
    \footnotesize
    \item[a] For Mo no electron is transferred between shells (spin flip within $4d^5 5s^1$), so replacing $\Delta v_{\mathrm{xc}}^{cv}$ by $K_c$ does not change the excitation energy to first order.
    \end{tablenotes}
    \end{threeparttable}
\end{table*}

\fi




\begin{acknowledgments}
L.R. would like to thank Alessandro Carbone and Tommaso Chiarotti for the many useful discussions.
N.M. acknowledges support from the Swiss National Science Foundation (SNSF) under grant number 213082.
This research was supported by the NCCR MARVEL, a National Centre of Competence in Research, funded by the Swiss National Science Foundation (grant number 205602). Claude (Anthropic) was used to assist with text editing and polishing. The authors reviewed all content and take full responsibility for it.
\end{acknowledgments}

\bibliography{references}

@article{Blochl,
	title = {Projector augmented-wave method},
	volume = {50},
	copyright = {http://link.aps.org/licenses/aps-default-license},
	issn = {0163-1829, 1095-3795},
	url = {https://link.aps.org/doi/10.1103/PhysRevB.50.17953},
	doi = {10.1103/PhysRevB.50.17953},
	language = {en},
	number = {24},
	urldate = {2025-01-27},
	journal = {Physical Review B},
	author = {Blöchl, P. E.},
	month = dec,
	year = {1994},
	pages = {17953--17979},
}

@article{Kresse,
  title = {From ultrasoft pseudopotentials to the projector augmented-wave method},
  author = {Kresse, G. and Joubert, D.},
  journal = {Phys. Rev. B},
  volume = {59},
  issue = {3},
  pages = {1758--1775},
  numpages = {0},
  year = {1999},
  month = {Jan},
  publisher = {American Physical Society},
  doi = {10.1103/PhysRevB.59.1758},
  url = {https://link.aps.org/doi/10.1103/PhysRevB.59.1758}
}

@article{exc_corr_2005,
    author = {Paier, Joachim and Hirschl, Robin and Marsman, Martijn and Kresse, Georg},
    title = {The Perdew–Burke–Ernzerhof exchange-correlation functional applied to the G2-1 test set using a plane-wave basis set},
    journal = {The Journal of Chemical Physics},
    volume = {122},
    number = {23},
    pages = {234102},
    year = {2005},
    month = {06},
    issn = {0021-9606},
    doi = {10.1063/1.1926272},
    url = {https://doi.org/10.1063/1.1926272},
}

@article{MLWF,
  title = {Maximally localized Wannier functions: Theory and applications},
  author = {Marzari, Nicola and Mostofi, Arash A. and Yates, Jonathan R. and Souza, Ivo and Vanderbilt, David},
  journal = {Rev. Mod. Phys.},
  volume = {84},
  issue = {4},
  pages = {1419--1475},
  numpages = {0},
  year = {2012},
  month = {Oct},
  publisher = {American Physical Society},
  doi = {10.1103/RevModPhys.84.1419},
  url = {https://link.aps.org/doi/10.1103/RevModPhys.84.1419}
}

@article{Dreyer22,
  title = {Quantum embedding methods for correlated excited states of point defects: Case studies and challenges},
  author = {Muechler, Lukas and Badrtdinov, Danis I. and Hampel, Alexander and Cano, Jennifer and R\"osner, Malte and Dreyer, Cyrus E.},
  journal = {Phys. Rev. B},
  volume = {105},
  issue = {23},
  pages = {235104},
  numpages = {19},
  year = {2022},
  month = {Jun},
  publisher = {American Physical Society},
  doi = {10.1103/PhysRevB.105.235104},
  url = {https://link.aps.org/doi/10.1103/PhysRevB.105.235104}
}

@article{hamann_optimized_2013,
	title = {Optimized norm-conserving {Vanderbilt} pseudopotentials},
	volume = {88},
	url = {https://link.aps.org/doi/10.1103/PhysRevB.88.085117},
	doi = {10.1103/PhysRevB.88.085117},
	number = {8},
	urldate = {2023-02-01},
	journal = {Physical Review B},
	author = {Hamann, D. R.},
	month = aug,
	year = {2013},
	pages = {085117},
}

@article{van_setten_pseudodojo_2018,
	title = {The {PseudoDojo}: {Training} and grading a 85 element optimized norm-conserving pseudopotential table},
	volume = {226},
	issn = {0010-4655},
	shorttitle = {The {PseudoDojo}},
	url = {https://www.sciencedirect.com/science/article/pii/S0010465518300250},
	doi = {10.1016/j.cpc.2018.01.012},
	urldate = {2023-02-01},
	journal = {Computer Physics Communications},
	author = {van Setten, M. J. and Giantomassi, M. and Bousquet, E. and Verstraete, M. J. and Hamann, D. R. and Gonze, X. and Rignanese, G. -M.},
	month = may,
	year = {2018},
	pages = {39--54},
}

@article{pslibrary,
title = {Pseudopotentials periodic table: From H to Pu},
journal = {Computational Materials Science},
volume = {95},
pages = {337-350},
year = {2014},
issn = {0927-0256},
doi = {10.1016/j.commatsci.2014.07.043},
url = {https://www.sciencedirect.com/science/article/pii/S0927025614005187},
author = {Andrea {Dal Corso}}
}

@article{wolfowicz2021quantum,
  title   = {Quantum guidelines for solid-state spin defects},
  author  = {Wolfowicz, Gary and Heremans, F. Joseph and Anderson, Christopher P. and Kanai, Shun
             and Seo, Hosung and Gali, Adam and Galli, Giulia and Awschalom, David D.},
  journal = {Nature Reviews Materials},
  volume  = {6}, number = {10}, pages = {906--925}, year = {2021},
  doi     = {10.1038/s41578-021-00306-y}
}

@article{dreyer2018first,
  title   = {First-Principles Calculations of Point Defects for Quantum Technologies},
  author  = {Dreyer, Cyrus E. and Alkauskas, Audrius and Lyons, John L. and Janotti, Anderson
             and Van de Walle, Chris G.},
  journal = {Annual Review of Materials Research},
  volume  = {48}, pages = {1--26}, year = {2018}
}

@article{kotliar2006electronic,
  title   = {Electronic structure calculations with dynamical mean-field theory},
  author  = {Kotliar, G. and Savrasov, S. Y. and Haule, K. and Oudovenko, V. S.
             and Parcollet, O. and Marianetti, C. A.},
  journal = {Reviews of Modern Physics},
  volume  = {78}, number = {3}, pages = {865--951}, year = {2006},
  doi     = {10.1103/RevModPhys.78.865}
}

@article{knizia2012density,
  title   = {Density Matrix Embedding: A Simple Alternative to Dynamical Mean-Field Theory},
  author  = {Knizia, Gerald and Chan, Garnet Kin-Lic},
  journal = {Physical Review Letters},
  volume  = {109}, number = {18}, pages = {186404}, year = {2012},
  doi     = {10.1103/PhysRevLett.109.186404}
}

@article{ma2021quantum,
  title   = {Quantum Embedding Theory for Strongly Correlated States in Materials},
  author  = {Ma, He and Sheng, Nan and Govoni, Marco and Galli, Giulia},
  journal = {Journal of Chemical Theory and Computation},
  volume  = {17}, number = {4}, pages = {2116--2125}, year = {2021},
  doi     = {10.1021/acs.jctc.0c01258}
}

@article{chiarotti2022,
  title   = {Unified Green's function approach for spectral and thermodynamic properties
             from algorithmic inversion of dynamical potentials},
  author  = {Chiarotti, Tommaso and Marzari, Nicola and Ferretti, Andrea},
  journal = {Physical Review Research},
  volume  = {4}, number = {1}, pages = {013242}, year = {2022},
  doi     = {10.1103/PhysRevResearch.4.013242}
}

@article{bockstedte2018abinitio,
  title   = {Ab initio description of highly correlated states in defects for realizing quantum bits},
  author  = {Bockstedte, Michel and Sch\"utz, Felix and Garratt, Timo and Iv\'ady, Viktor and Gali, Adam},
  journal = {npj Quantum Materials}, volume = {3}, number = {1}, pages = {31}, year = {2018}
}

@article{ma2020firstprinciples,
  title   = {First-principles studies of strongly correlated states in defect spin qubits in diamond},
  author  = {Ma, He and Sheng, Nan and Govoni, Marco and Galli, Giulia},
  journal = {Physical Chemistry Chemical Physics}, volume = {22}, number = {44},
  pages   = {25522--25527}, year = {2020}
}

@article{thiering2019product,
  title   = {The $(e_g \otimes e_u) \otimes E_g$ product Jahn--Teller effect in the neutral
             group-IV vacancy quantum bits in diamond},
  author  = {Thiering, G\'ergo and Gali, Adam},
  journal = {npj Computational Materials}, volume = {5}, number = {1}, pages = {18}, year = {2019}
}

@article{maze2011properties,
  title   = {Properties of nitrogen-vacancy centers in diamond: the group theoretic approach},
  author  = {Maze, J. R. and Gali, A. and Togan, E. and Chu, Y. and Trifonov, A. and Kaxiras, E.
             and Lukin, M. D.},
  journal = {New Journal of Physics}, volume = {13}, number = {2}, pages = {025025}, year = {2011}
}

@article{lischka2018multireference,
  title   = {Multireference approaches for excited states of molecules},
  author  = {Lischka, Hans and Nachtigallov\'a, Dana and Aquino, Adelia J. A. and Szalay, P\'eter G.
             and Plasser, Felix and Machado, Francisco B. C. and Barbatti, Mario},
  journal = {Chemical Reviews}, volume = {118}, number = {15}, pages = {7293--7361}, year = {2018}
}

@article{weber2010quantum,
  title   = {Quantum computing with defects},
  author  = {Weber, J. R. and Koehl, W. F. and Varley, J. B. and Janotti, A. and Buckley, B. B.
             and Van de Walle, C. G. and Awschalom, D. D.},
  journal = {Proceedings of the National Academy of Sciences}, volume = {107}, number = {19},
  pages   = {8513--8518}, year = {2010}
}

@article{koehl2011room,
  title   = {Room temperature coherent control of defect spin qubits in silicon carbide},
  author  = {Koehl, William F. and Buckley, Brian B. and Heremans, F. Joseph and Calusine, Greg and Awschalom, David D.},
  journal = {Nature},
  volume  = {479},
  pages   = {84--87},
  year    = {2011},
  doi     = {10.1038/nature10516}
}

@article{schirhagl2014nitrogen,
  title   = {Nitrogen-vacancy centers in diamond: nanoscale sensors for physics and biology},
  author  = {Schirhagl, Romana and Chang, Kevin and Loretz, Michael and Degen, Christian L.},
  journal = {Annual Review of Physical Chemistry}, volume = {65}, pages = {83--105}, year = {2014}
}

@article{nguyenlan2016rigorous,
  title   = {Rigorous ab initio quantum embedding for quantum chemistry using Green's function
             theory: Screened interaction, nonlocal self-energy relaxation, orbital basis,
             and chemical accuracy},
  author  = {Nguyen Lan, Tran and Kananenka, Alexei A. and Zgid, Dominika},
  journal = {Journal of Chemical Theory and Computation}, volume = {12}, number = {10},
  pages   = {4856--4870}, year = {2016}
}

@article{seeLaa_2015,
   title={Communication: Towards {\textit{ab initio}} self-energy embedding theory in quantum chemistry},
   volume={143},
   pages={241102},
   ISSN={1089-7690},
   url={http://dx.doi.org/10.1063/1.4938562},
   DOI={10.1063/1.4938562},
   number={24},
   journal={The Journal of Chemical Physics},
   publisher={AIP Publishing},
   author={Lan, Tran Nguyen and Kananenka, Alexei A. and Zgid, Dominika},
   year={2015},
   month=Dec }

@article{vorwerk2022quantum,
  title   = {Quantum embedding theories to simulate condensed systems on quantum computers},
  author  = {Vorwerk, Christian and Sheng, Nan and Govoni, Marco and Huang, Benchen and Galli, Giulia},
  journal = {Nature Computational Science}, volume = {2}, number = {7}, pages = {424--432}, year = {2022}
}

@article{Chen_2025,
   title={Advances in Quantum Defect Embedding Theory},
   volume={21},
   ISSN={1549-9626},
   url={http://dx.doi.org/10.1021/acs.jctc.5c00559},
   DOI={10.1021/acs.jctc.5c00559},
   number={16},
   journal={Journal of Chemical Theory and Computation},
   publisher={American Chemical Society (ACS)},
   author={Chen, Siyuan and Yu, Victor Wen-zhe and Jin, Yu and Govoni, Marco and Galli, Giulia},
   year={2025},
   month=Aug, pages={7797–7812} }

@article{sun2016quantum,
  title   = {Quantum embedding theories},
  author  = {Sun, Qiming and Chan, Garnet Kin-Lic},
  journal = {Accounts of Chemical Research}, volume = {49}, number = {12},
  pages   = {2705--2712}, year = {2016}
}

@article{marzari2021electronic,
  author  = {Marzari, Nicola and Ferretti, Andrea and Wolverton, Chris},
  title   = {Electronic-structure methods for materials design},
  journal = {Nature Materials},
  volume  = {20},
  number  = {6},
  pages   = {736--749},
  year    = {2021},
  doi     = {10.1038/s41563-021-01013-3}
}

@article{Jones1989DFT,
  title = {The density functional formalism, its applications and prospects},
  author = {Jones, R. O. and Gunnarsson, O.},
  journal = {Reviews of Modern Physics},
  volume = {61},
  number = {3},
  pages = {689--746},
  year = {1989},
  doi = {10.1103/RevModPhys.61.689}
}

@article{hamann1979norm,
  author  = {Hamann, D. R. and Schl{\"u}ter, M. and Chiang, C.},
  title   = {Norm-Conserving Pseudopotentials},
  journal = {Physical Review Letters},
  volume  = {43},
  number  = {20},
  pages   = {1494--1497},
  year    = {1979},
  doi     = {10.1103/PhysRevLett.43.1494},
  publisher = {American Physical Society}
}

@article{mrci2006,
  author  = {Balabanov, Nikolai B. and Peterson, Kirk A.},
  title   = {Basis Set Limit Electronic Excitation Energies, Ionization Potentials, and Electron Affinities for the 3d Transition Metal Atoms: Coupled Cluster and Multireference Methods},
  journal = {The Journal of Chemical Physics},
  year    = {2006},
  volume  = {125},
  number  = {7},
  pages   = {074110},
  doi     = {10.1063/1.2335444}
}

@misc{nist_asd,
  author       = {Kramida, A. and Ralchenko, Yu. and Reader, J. and {NIST ASD Team}},
  title        = {{NIST} Atomic Spectra Database (version 5.12)},
  howpublished = {\url{https://physics.nist.gov/asd}},
  year         = {2024},
  note         = {National Institute of Standards and Technology, Gaithersburg, MD},
  doi          = {10.18434/T4W30F}
}

@article{giannozzi_quantum_2009,
	title = {{QUANTUM} {ESPRESSO}: a modular and open-source software project for quantum simulations of materials},
	volume = {21},
	issn = {0953-8984},
	shorttitle = {{QUANTUM} {ESPRESSO}},
	url = {https://dx.doi.org/10.1088/0953-8984/21/39/395502},
	doi = {10.1088/0953-8984/21/39/395502},
	number = {39},
	urldate = {2022-12-06},
	journal = {Journal of Physics: Condensed Matter},
	author = {Giannozzi, Paolo and Baroni, Stefano and Bonini, Nicola and Calandra, Matteo and Car, Roberto and Cavazzoni, Carlo and Ceresoli, Davide and Chiarotti, Guido L. and Cococcioni, Matteo and Dabo, Ismaila and Corso, Andrea Dal and Gironcoli, Stefano de and Fabris, Stefano and Fratesi, Guido and Gebauer, Ralph and Gerstmann, Uwe and Gougoussis, Christos and Kokalj, Anton and Lazzeri, Michele and Martin-Samos, Layla and Marzari, Nicola and Mauri, Francesco and Mazzarello, Riccardo and Paolini, Stefano and Pasquarello, Alfredo and Paulatto, Lorenzo and Sbraccia, Carlo and Scandolo, Sandro and Sclauzero, Gabriele and Seitsonen, Ari P. and Smogunov, Alexander and Umari, Paolo and Wentzcovitch, Renata M.},
	month = sep,
	year = {2009},
	pages = {395502},
}

@article{sun2020pyscf,
  author  = {Sun, Qiming and Zhang, Xing and Banerjee, Samragni and Bao, Peng and Barbry, Marc and Blunt, Nick S. and Bogdanov, Nikolay A. and Booth, George H. and Chen, Jia and Cui, Zhi-Hao and Eriksen, Janus J. and Gao, Yang and Guo, Sheng and Hermann, Jan and Hermes, Matthew R. and Koh, Kevin and Koval, Peter and Lehtola, Susi and Li, Zhendong and Liu, Junzi and Mardirossian, Narbe and McClain, James D. and Motta, Mario and Mussard, Bastien and Pham, Hung Q. and Pulkin, Artem and Purwanto, Wirawan and Robinson, Paul J. and Ronca, Enrico and Sayfutyarova, Elvira R. and Scheurer, Maximilian and Schurkus, Henry F. and Smith, James E. T. and Sun, Chong and Sun, Shi-Ning and Upadhyay, Shiv and Wagner, Lucas K. and Wang, Xiao and White, Alec and Whitfield, James Daniel and Williamson, Mark J. and Wouters, Sebastian and Yang, Jun and Yu, Jason M. and Zhu, Tianyu and Berkelbach, Timothy C. and Sharma, Sandeep and Sokolov, Alexander Yu. and Chan, Garnet Kin-Lic},
  title   = {Recent developments in the {PySCF} program package},
  journal = {The Journal of Chemical Physics},
  volume  = {153},
  number  = {2},
  pages   = {024109},
  year    = {2020},
  doi     = {10.1063/5.0006074}
}

@article{aryasetiawan2004frequency,
  author  = {Aryasetiawan, F. and Imada, M. and Georges, A. and Kotliar, G. and Biermann, S. and Lichtenstein, A. I.},
  title   = {Frequency-dependent local interactions and low-energy effective models from electronic structure calculations},
  journal = {Physical Review B},
  volume  = {70},
  number  = {19},
  pages   = {195104},
  year    = {2004},
  doi     = {10.1103/PhysRevB.70.195104}
}

@article{levine2021cas,
  author  = {Levine, Benjamin G. and Durden, Andrew S. and Esch, Michael P.
             and Liang, Fangchun and Shu, Yinan},
  title   = {{CAS} without {SCF} --- Why to use {CASCI} and where to get the orbitals},
  journal = {The Journal of Chemical Physics},
  volume  = {154},
  number  = {9},
  pages   = {090902},
  year    = {2021},
  doi     = {10.1063/5.0042147}
}

@article{Louie1982NLCC,
  author  = {Steven G. Louie and Sverre Froyen and Marvin L. Cohen},
  title   = {Nonlinear Ionic Pseudopotentials in Spin-Density-Functional Calculations},
  journal = {Physical Review B},
  volume  = {26},
  number  = {4},
  pages   = {1738--1742},
  year    = {1982},
  month   = aug,
  doi     = {10.1103/PhysRevB.26.1738},
  url     = {https://doi.org/10.1103/PhysRevB.26.1738}
}

@article{kato1957,
  author  = {Kato, Tosio},
  title   = {On the eigenfunctions of many-particle systems in quantum mechanics},
  journal = {Communications on Pure and Applied Mathematics},
  volume  = {10},
  number  = {2},
  pages   = {151--177},
  year    = {1957},
  doi     = {10.1002/cpa.3160100201}
}

@article{perdew1996,
  title = {Generalized Gradient Approximation Made Simple},
  author = {Perdew, John P. and Burke, Kieron and Ernzerhof, Matthias},
  journal = {Phys. Rev. Lett.},
  volume = {77},
  issue = {18},
  pages = {3865--3868},
  numpages = {0},
  year = {1996},
  month = {Oct},
  publisher = {American Physical Society},
  doi = {10.1103/PhysRevLett.77.3865},
  url = {https://link.aps.org/doi/10.1103/PhysRevLett.77.3865}
}

@article{dunning1989gaussian,
  author  = {Dunning, Thom H.},
  title   = {Gaussian basis sets for use in correlated molecular calculations. {I}. The atoms boron through neon and hydrogen},
  journal = {The Journal of Chemical Physics},
  volume  = {90},
  number  = {2},
  pages   = {1007--1023},
  year    = {1989},
  doi     = {10.1063/1.456153}
}

@article{balabanov2005systematically,
  author  = {Balabanov, Nikolai B. and Peterson, Kirk A.},
  title   = {Systematically convergent basis sets for transition metals. {I}. All-electron correlation consistent basis sets for the 3\emph{d} elements {Sc}--{Zn}},
  journal = {The Journal of Chemical Physics},
  volume  = {123},
  number  = {6},
  pages   = {064107},
  year    = {2005},
  doi     = {10.1063/1.1998907}
}

@article{simula2025transcorrelated,
  author  = {Simula, Kristoffer and Filip, Maria-Andreea and Alavi, Ali},
  title   = {Transcorrelated Theory for Transition-Metal Atoms},
  journal = {Physical Review A},
  volume  = {112},
  number  = {3},
  pages   = {032805},
  year    = {2025},
  doi     = {10.1103/2ttg-789l}
}

@misc{ale2026,
      title={Sum-over-poles framework for quantum embedding to approach the real-frequency axis}, 
      author={Alessandro Carbone and Massimo Capone and Nicola Marzari and Tommaso Chiarotti},
      year={2026},
      eprint={2610.28472},
      archivePrefix={arXiv},
      primaryClass={cond-mat.str-el},
      url={https://arxiv.org/abs/2610.28472}, 
}

@article{xu2010paw,
  title = {Projector augmented wave formulation of {H}artree-{F}ock calculations of electronic structure},
  author = {Xu, Xiao and Holzwarth, N. A. W.},
  journal = {Phys. Rev. B},
  volume = {81},
  issue = {24},
  pages = {245105},
  year = {2010},
  month = {Jun},
  publisher = {American Physical Society},
  doi = {10.1103/PhysRevB.81.245105},
  url = {https://link.aps.org/doi/10.1103/PhysRevB.81.245105}
}

@article{nomura2012effective,
  title = {Effective on-site interaction for dynamical mean-field theory},
  author = {Nomura, Yusuke and Kaltak, Merzuk and Nakamura, Kazuma and Taranto, Ciro and Sakai, Shiro and Toschi, Alessandro and Arita, Ryotaro and Held, Karsten and Kresse, Georg and Imada, Masatoshi},
  journal = {Phys. Rev. B},
  volume = {86},
  issue = {8},
  pages = {085117},
  year = {2012},
  month = {Aug},
  publisher = {American Physical Society},
  doi = {10.1103/PhysRevB.86.085117},
  url = {https://link.aps.org/doi/10.1103/PhysRevB.86.085117}
}

@article{pizzi2020wannier90,
  title   = {Wannier90 as a community code: new features and applications},
  author  = {Pizzi, Giovanni and Vitale, Valerio and Arita, Ryotaro and Bl{\"u}gel, Stefan and Freimuth, Frank and G{\'e}ranton, Guillaume and Gibertini, Marco and Gresch, Dominik and Johnson, Charles and Koretsune, Takashi and Iba{\~n}ez-Azpiroz, Julen and Lee, Hyungjun and Lihm, Jae-Mo and Marchand, Daniel and Marrazzo, Antimo and Mokrousov, Yuriy and Mustafa, Jamal I. and Nohara, Yoshiro and Nomura, Yusuke and Paulatto, Lorenzo and Ponc{\'e}, Samuel and Ponweiser, Thomas and Qiao, Junfeng and Th{\"o}le, Florian and Tsirkin, Stepan S. and Wierzbowska, Ma{\l}gorzata and Marzari, Nicola and Vanderbilt, David and Souza, Ivo and Mostofi, Arash A. and Yates, Jonathan R.},
  journal = {Journal of Physics: Condensed Matter},
  volume  = {32},
  number  = {16},
  pages   = {165902},
  year    = {2020},
  doi     = {10.1088/1361-648X/ab51ff}
}

@article{kresse1996efficient,
  author  = {Kresse, G. and Furthm{\"u}ller, J.},
  title   = {Efficient iterative schemes for \emph{ab initio} total-energy calculations using a plane-wave basis set},
  journal = {Physical Review B},
  volume  = {54},
  number  = {16},
  pages   = {11169--11186},
  year    = {1996},
  doi     = {10.1103/PhysRevB.54.11169}
}

@article{kleinman1982efficacious,
  author  = {Kleinman, Leonard and Bylander, D. M.},
  title   = {Efficacious Form for Model Pseudopotentials},
  journal = {Physical Review Letters},
  volume  = {48},
  number  = {20},
  pages   = {1425--1428},
  year    = {1982},
  doi     = {10.1103/PhysRevLett.48.1425}
}

@article{lowdin1950nonorthogonality,
  author  = {L{\"o}wdin, Per-Olov},
  title   = {On the Non-Orthogonality Problem Connected with the Use of Atomic Wave Functions in the Theory of Molecules and Crystals},
  journal = {The Journal of Chemical Physics},
  volume  = {18},
  number  = {3},
  pages   = {365--375},
  year    = {1950},
  doi     = {10.1063/1.1747632}
}

@article{dupuy2019discretization,
  author  = {Dupuy, Mi-Song},
  title   = {Discretization Error Cancellation in the Plane-Wave Approximation of Periodic {H}amiltonians with {C}oulomb Singularities},
  journal = {Journal of Scientific Computing},
  volume  = {80},
  number  = {2},
  pages   = {859--877},
  year    = {2019},
  doi     = {10.1007/s10915-019-00959-6}
}

@article{prb1997,
  title = {Maximally localized generalized Wannier functions for composite energy bands},
  author = {Marzari, Nicola and Vanderbilt, David},
  journal = {Phys. Rev. B},
  volume = {56},
  issue = {20},
  pages = {12847--12865},
  numpages = {0},
  year = {1997},
  month = {Nov},
  publisher = {American Physical Society},
  doi = {10.1103/PhysRevB.56.12847},
  url = {https://link.aps.org/doi/10.1103/PhysRevB.56.12847}
}

@article{kendall1992electron,
  author  = {Kendall, Rick A. and Dunning, Thom H. and Harrison, Robert J.},
  title   = {Electron affinities of the first-row atoms revisited. {S}ystematic basis sets and wave functions},
  journal = {The Journal of Chemical Physics},
  volume  = {96},
  number  = {9},
  pages   = {6796--6806},
  year    = {1992},
  doi     = {10.1063/1.462569}
}

@book{huber1979constants,
  author    = {Huber, K. P. and Herzberg, G.},
  title     = {Molecular Spectra and Molecular Structure {IV}. {C}onstants of Diatomic Molecules},
  publisher = {Springer US},
  year      = {1979},
  doi       = {10.1007/978-1-4757-0961-2}
}

\end{document}